\documentclass[superscriptaddress,nofootinbib,tightenlines,preprint]{revtex4-1}
\pdfoutput=1
\usepackage[utf8]{inputenc}

\usepackage[pdftex,breaklinks,colorlinks,linktocpage,
citecolor=blue,
urlcolor=blue]{hyperref}

\usepackage{bm}
\usepackage{amssymb}
\usepackage{amsfonts}
\usepackage{mathrsfs}
\usepackage{amsmath}
\usepackage{amsthm}
\usepackage{xcolor}
\usepackage{bbold}
\usepackage{braket}
\usepackage{physics}
\usepackage{mathtools}
\usepackage{graphicx}
\usepackage{cases}
\usepackage{comment}
\usepackage{subcaption}

\newcommand{\be}{\begin{equation}}
\newcommand{\ee}{\end{equation}}
\newcommand{\bea}{\begin{eqnarray}}
\newcommand{\eea}{\end{eqnarray}}
\def\bml{\begin{subequations}}
\def\blea{\bml\begin{eqnarray}}
\def\eml{\end{subequations}}
\def\elea{\end{eqnarray}\eml}

\def\cA{{\mathcal A}}

\def\cC{{\mathcal C}}
\def\cD{{\mathcal D}}

\def\cL{{\mathcal L}}
\def\cM{{\mathcal M}}

\def\cO{{\mathcal O}}

\def\cR{{\mathcal R}}
\def\cS{{\mathcal S}}
\def\cT{{\mathcal T}}

\def\gH{{\mathfrak H}}

\newtheorem{theorem}{Theorem}[section]

\newtheorem{proposition}[theorem]{Proposition}
\theoremstyle{definition}
\newtheorem{definition}{Definition}[section]
\newtheorem{remark}{Remark}[section]

\def\d{\mathrm{d}}
\def\e{\mathrm{e}}
\newcommand{\wick}[1]{{:}#1{:}}

\newcommand{\expvalom}[1]{\expval{\wick{#1}}_\omega}

\newcommand\eqC{\stackrel{\mbox{\tiny $\cS$}}{=}}
\newcommand\leqC{\stackrel{\mbox{\tiny $\cS$}}{<}}
\newcommand\geqC{\stackrel{\mbox{\tiny $\cS$}}{>}}

\newcommand\eqH{\stackrel{\mbox{\tiny $\gH$}}{=}}
\newcommand\leqH{\stackrel{\mbox{\tiny $\gH$}}{<}}
\newcommand\geqH{\stackrel{\mbox{\tiny $\gH$}}{>}}

\newcommand{\Eq}{Eq.\,}
\newcommand{\Eqs}{Eqs.\,}

\date{\rule{0pt}{1cm}\today}

\makeatletter
\newenvironment{equations}[1][]{\subequations\ifx\relax#1\relax\else\label{#1}\fi\align\ignorespaces}{\endalign\ignorespacesafterend\endsubequations}
\def\@spliteq#1{\be\begin{split}#1\end{split}\ee}
\newcommand{\bes}{\begin{equations}}
\newcommand{\ees}{\end{equations}}

\usepackage{etoolbox}
\makeatletter
\pretocmd{\frontmatter@abstractheading}{\vspace{1em}}{}{}
\makeatother

\begin{document}

\title{Semiclassical Homogeneous Gravitational Collapse of a Conformally Coupled Field: An Initial Value Problem Approach}

\author{Eleni-Alexandra Kontou}
\email{eleni.kontou@kcl.ac.uk}
\affiliation{Department of Mathematics, King’s College London, Strand, London WC2R 2LS, UK \\[0.2cm]}

\author{Paolo Meda}
\email{paolo.meda@unitn.it}
\affiliation{Dipartimento di Matematica, Università di Trento \& GNFM-INdAM \& TIFPA-INFN, Italy}

\begin{abstract}
We study the homogeneous gravitational collapse of a conformally coupled massless quantum field in $3+1$ dimensions, formulated as an initial value problem for the semiclassical Einstein equation. The collapsing region is modeled by a closed Friedmann--Lema\^{i}tre--Robertson--Walker spacetime with a time-dependent scale factor, generalizing the classical Oppenheimer--Snyder model. We first show that this model is inconsistent if the quantum state is assumed to describe pure dust. Allowing for non-vanishing energy density and pressure, we then analyze the evolution of the scale factor using techniques developed for solutions of the semiclassical Einstein equation in cosmological spacetimes. In contrast to previous work, we retain the full renormalization freedom. For a range of renormalization parameters, we find solutions that avoid the singularity by undergoing a bounce. However, these bounces either occur at Planckian scales or take place before the collapsing region crosses its apparent horizon, consistent with the singularity theorems. Finally, we show that the bouncing solutions violate the null energy condition.
\end{abstract}

\maketitle

\tableofcontents

\newpage

\section*{Introduction}
\label{sec:introduction}

Gravitational collapse provides a natural setting in which to investigate how quantum matter affects the evolution of spacetime geometry. One of the first models of gravitational collapse involving classical matter is the Oppenheimer--Snyder model, which describes the contraction of a homogeneous spherical star of pressureless dust by matching a portion of a closed Friedmann--Lema\^{i}tre--Robertson--Walker (FLRW) spacetime to a static Schwarzschild exterior~\cite{Oppenheimer1939}. 

In Semiclassical Gravity, the spacetime metric is treated classically, whereas matter is described by a quantum field, whose renormalized stress-energy tensor acts as a source for the geometry
\be
\label{eqn:semiclassical-Einstein}
    G_{\mu\nu} = 8 \pi G \expvalom{{T_{\mu\nu}}},
\ee
where $\omega$ is a sufficiently regular state for the quantum matter\,\footnote{In this paper, we shall consider the cosmological constant as a pure quantum contribution arising as renormalization freedom of the renormalised quantum stress-energy tensor; equivalently, we shall set the classical contribution $\Lambda = 0$ in the Einstein-Hilbert Lagrangian. The Semiclassical Einstein Equation \eqref{eqn:semiclassical-Einstein} is written in units $\hbar = c =1$.}. The renormalised expectation value depends on both the state and the geometry, so the backreaction problem requires their compatibility from the initial hypersurface onwards. However, the semiclassical dynamics is in striking contrast with the classical counterpart, because the local and covariant construction of the renormalised quantum stress-energy tensor provides finite renormalisation freedoms depending on the curvature which contain higher derivatives of the metric \cite{Hollands2004,Moretti2003,Decanini2008}. Such contributions can drastically modify both the evolution equations and the admissible initial data required in an initial-value formulation, since the higher order of the differential equation governing the evolution can change the constraints that the initial data should satisfy \cite{Meda2021a,Juarez-Aubry2023}.

Quantum backreaction in spherical symmetry has been investigated in several settings, including numerical analysis of quantum scalar field collapse, see, e.g.,~\cite{Berczi2022,Tomasevic2025}, and evaporation of dynamical black holes~\cite{Meda2021b}. Conformal quantum matter have been also included self-consistently in model of static stellar interiors~\cite{Melella2025}. An early study of backreaction of a conformal quantum field on collapsing dust cloud was also given in~\cite{Kennedy1989}. Furthermore, in \cite{Buoninfante2025} the evolution of a homogeneous dust interior constrained by junction conditions at the boundary was studied in classical quadratic gravity with a curvature-squared term. These developments motivate a closer analysis of the initial-value problem for a homogeneous interior whose source is itself a quantum field.

The aim of this work is to formulate such an initial-value problem for a finite comoving portion of a closed FLRW spacetime, using the classical
Oppenheimer--Snyder configuration to guide partially the choice of initial data. The unique matter source is provided by a quantum matter field is modeled by a massless, conformally coupled scalar Klein--Gordon field, while the properties of the collapsing star, such as the mass, the radius, and the thin shell, are derived by the geometric properties of spherically symmetric spacetimes. In this way, the initial mass and radius are defined intrinsically, without requiring an exterior solution to prescribe them. In addition to these quantities, our construction focuses on the initial pressure and the semiclassical energy constraint in order to determine a consistent evolution of the interior geometry.

We first describe the quantum field on the full closed FLRW spacetime and then restrict the resulting homogeneous and isotropic expectation values to
the finite interior region. Closed FLRW spacetimes admit the standard algebraic quantisation of the Klein--Gordon field, with discrete spatial
modes on the three-sphere and suitable Hadamard states~\cite{Luders1990,Junker2002,Olbermann2007}. Moreover, within the class of homogeneous and isotropic Hadamard states, the renormalised stress-energy tensor has perfect-fluid form. Following the strategy used for spatially flat cosmological models~\cite{Meda2021a}, we formulate the geometric evolution through the traced semiclassical Einstein equation, supplemented by the energy equation on the initial hypersurface. Since the quantum field is massless and conformally coupled to the spacetime curvature, the trace does not contain state-dependent contributions, but it is fully determined by the quantum trace anomaly and the finite renormalisation freedom $\gamma$ associated to the $R^2$ counterterm in the higher-order Einstein--Hilbert Lagrangian. On conformally flat backgrounds this structure allows an explicit reconstruction of the stress-energy tensor~\cite{Brown1977,Bunch1977,Decanini2008,Wald1978}. Actually, homogeneity, isotropy, and conservation determine it up to a traceless radiation-like contribution with energy density $C_\omega/a^4$ depending on the choice of the quantum state. In our analyses, we study the sector $C_\omega=0$, in which the renormalised quantum stress-energy tensor is determined by the geometric terms, including the ones coming from the vacuum polarization. For further analytic and numerical analyses about the backreaction problem in FLRW spacetimes involving also traceless radiation-like contributions, see \cite{Fischetti1979} and Anderson's papers \cite{AndersonI,AndersonII,AndersonIII,AndersonIV}.

For non-vanishing $\gamma$, the traced equation is fourth order in the scale factor. Order reduction offers an established prescription for treating such equations perturbatively~\cite{Parker1993,Simon1990}. Particularly relevant to the present setting is the work of Gao, Anderson, and Link, who studied quantum backreaction in initially contracting closed Robertson--Walker cosmologies with a positive cosmological constant and compared several order-reduction methods~\cite{Gao2023}. Here, we retain the full fourth-order equation and investigate its constrained initial-value formulation for the finite interior. This approach makes it possible to examine the role of the higher derivatives without imposing a perturbative reduction of the evolution equation.

For initially contracting or expanding configurations with nonzero initial velocity and non-vanishing $\gamma$, we prescribe the initial radius and Misner--Sharp mass, fix the second derivative of the scale factor by requiring vanishing initial renormalised pressure, and determine its third derivative through the semiclassical energy constraint. For each compatible set of initial data with positive initial scale factor, the resulting fourth-order ordinary differential equation in the conformal time admits a unique local solution, which extends uniquely to a maximal interval of conformal time. The initial zero-pressure condition connects this prescription to the classical dust model, while allowing the pressure to evolve according to the quantum source. We show that an exactly pressureless Oppenheimer--Snyder interior cannot persist on a time interval under the stated massless conformal assumptions, for any value of the renormalisation freedom $\gamma$. We also analyse the degeneracy of the initial constraint for data at rest. In the sector $\gamma=0$ and $C_\omega=0$, we recover the anomaly-driven closed de Sitter solution \cite{Nojiri2000}. In particular, we use its trapping horizon, already studied in \cite{Harada2018}, to analyze the marginal spheres of the contracting and expanding stellar interior, and hence determine when they cross the comoving boundary.

The evolution of trapped symmetry spheres supplies a local geometric diagnostic of the interior dynamics. We use the null expansions and the Misner--Sharp mass to locate marginal spheres in the stellar interior~\cite{Hayward1998}, and then to classify the associated trapping horizons~\cite{Hayward1994,Helou2017}; this geometric analysis still holds in the case of violation of the null energy condition. On the other hand, the determination of an event horizon would require a semiclassical exterior matched to the interior, thus an analysis of the global causal structure which goes beyond the scope of this work (actually, a Schwarzschild exterior would be incompatible with the non-vanishing conformal trace anomaly~\cite{ChristensenFulling}). 

Eventually, to analyse the evolution of the scale factor for non-vanishing $\gamma$, we solve the equations numerically and explore the parameter space. In contrast to the classical collapse model, we find non-singular, bouncing solutions. However, these bounces either occur at Planckian scales or take place before the collapsing region crosses its apparent horizon. Examining the null energy condition along these solutions, we find that it is violated. The averaged null energy condition can remain satisfied or be violated\footnote{Strictly speaking, we verify the averaged condition only along future half-geodesics, since no complete null geodesic remains within the stellar interior; the integration starts at the center of the star on the initial hypersurface.}.

\textbf{Outline}. The paper is organised as follows. Section~\ref{sec:geometry} introduces the closed FLRW geometry, its local horizon structure, and the classical Oppenheimer--Snyder solution. Section~\ref{sec:semiclass-coll} describes the quantum field, its renormalised stress-energy tensor, and the semiclassical initial-value formulation. Section~\ref{sec:semiclass-collapse-conformal} specialises to massless conformally coupled matter and develops the constrained evolution, the obstruction to pressureless dynamics. Section~\ref{sec:numerics} contains the numerical results while Section~\ref{sec:energyconditions} examines the null energy condition both analytically and numerically.

\section{The Geometry of Collapse}
\label{sec:geometry}

In this section we describe the spacetime we consider in this collapse model and discuss its horizon structure. then we introduce the classical Oppenheimer--Snyder collapse which describes the evolution of spherically symmetric classical dust. 

\subsection{Closed Friedmann–Lema\^{i}tre–Robertson–Walker metrics}
\label{sec:closed-FLRW-geometry}

We consider a closed Friedmann--Lema\^{i}tre--Robertson--Walker (FLRW) spacetime, whose line element in the signature convention $(-,+,+,+)$ can be written either in cosmic time $\tau$ or in conformal time $\eta$ as
\be
\label{eqn:RW-metric}
    \d s^2_{FLRW} = -\d \tau^2 + a^2(\tau)
    \left( \d\chi^2+\sin^2\chi\,\d\Omega_2^2 \right) =  a^2(\eta) \left(-\d \eta^2 + \d \chi^2 + \sin^2 \chi \,\d\Omega_2^2\right),
\ee	
where
\begin{equation}
    \d\tau= a(\eta)\, \d\eta,
    \qquad
    \d\Omega_2^2=d\vartheta^2+\sin^2\vartheta\,d\varphi^2.
\end{equation}
In these conventions, the scale factor $a$ has dimensions of length, as it is modeling the dynamical radius of the star, whereas both $\chi$ and $\eta$ are dimensionless. The conformal time $\eta$ admits values in an interval $I \subset \mathbb{R}$ determined by the solution.

A complete spatial section has topology $\mathbb{S}^3$ and is covered by $0\leq\chi\leq\pi$. We will consider only the stellar region
\begin{equation}
\label{eqn:star-region}
    0\leq\chi\leq\chi_0<\frac{\pi}{2} \,.
\end{equation}
The restriction $\chi_0<\pi/2$ ensures that the areal radius increases monotonically from the regular center to the stellar surface.
For later purposes, we introduce the ``Hubble function''
\be
\label{eqn:Hubble}
   H \doteq \frac{a'}{a} \,,
\ee
which describe the expansion/contraction rate of the star. Furthermore, denoting with primes the derivative with respect to the conformal time $\eta$, we list some curvature quantities evaluated on FLRW spacetimes,
\bea
    G_{\eta\eta} &=& 3 \left( 1 + H^2 \right) = 3 \left[ 1 + \left( \frac{a'}{a} \right)^2 \right], \label{eqn:Einstein-eta} \\
    G_{\chi\chi} &=& - \left( 2H' + H^2 + 1 \right) = - \left[ 2 \frac{a''}{a} - \left( \frac{a'}{a} \right)^2 + 1 \right], \label{eqn:Einstein-chi} \\
    R &=& \frac{6}{a^2} \left( H' + H^2 + 1 \right) = \frac{6}{a^2} \left( \frac{a''}{a} + 1 \right). \label{eqn:Ricci}
\eea

The metric \eqref{eqn:RW-metric} is manifestly spherically symmetric and can be decomposed as
\be 
     \d s^2= h_{AB}\,\d x^A \d x^B + \mathcal{R}^2\,\d \Omega_2^2 \,,
    \qquad
    h_{AB}\,\d x^A \d x^B = a^2(\eta)\left(-\d\eta^2 + \d\chi^2\right),
\ee
where
\be
    \label{eq:areal-radius}
    \mathcal{R}(\eta,\chi) \doteq a(\eta)\sin\chi \in \cC^{\infty}(\Gamma)
\ee
is the areal radius of the star corresponding to $4 \pi \mathcal{R}^2$ which measures the curvature of each sphere. Here, $\Gamma$ is a two-dimensional space normal to $\mathbb{S}^2$ labeled by coordinates $x^A=(\eta,\chi)$. 

The scalar characterising the radial gradient of the areal radius is 
\be
\label{eqn:gradient-areal-radius}
    h^{AB}\partial_A\mathcal{R}\,\partial_B\mathcal{R} = \cos^2\chi-H^2\sin^2\chi,
\ee
such that the Misner--Sharp mass \cite{MisnerSharp} 
\be
\label{eqn:Misner-Sharp-def}
    m_{\mathrm{MS}} \doteq \frac{\mathcal{R}}{2G} \left(1-h^{AB}\partial_A\mathcal{R}\,\partial_B\mathcal{R}\right)
\ee
reads in closed FLRW geometry as
\be
\label{eqn:Misner-Sharp}
    m_{\mathrm{MS}}(\eta,\chi) = \frac{a}{2G} \sin^3\chi\left(1+H^2\right).
\ee

\subsection{Horizons}

One may introduce the two future-directed null vectors
\be
 \label{eq:null-vectors-FLRW}
    \ell_\pm \doteq \frac{1}{a} \left(\partial_\eta\pm\partial_\chi\right), \qquad g(\ell_+,\ell_-) = -2,
\ee
where $\ell_+$ points towards increasing $\chi$, thus describing outgoing light rays. In this normalization, the corresponding expansion parameters read
\be
\label{eq:null-expansions-FLRW}
    \theta_\pm \doteq \frac{2}{\mathcal{R}} \ell_\pm(\mathcal{R}) = \frac{2}{a} \left(H \pm \cot\chi \right).
\ee 
With respect to $\theta_\pm$, \Eq \eqref{eqn:gradient-areal-radius} can be written as 
\be
\label{eqn:theta-product}
\theta_+\theta_- = \frac{4}{a^2} \left(H^2-\cot^2\chi \right) = -\frac{4}{\mathcal{R}^2} h^{AB}\partial_A\mathcal{R}\,\partial_B\mathcal{R} =
    -\frac{4}{\mathcal{R}^2} \left(1-\frac{2Gm_{\mathrm{MS}}}{\mathcal{R}} \right).
\ee
In the stellar region given by \Eq \eqref{eqn:star-region} $\cot\chi > 0$, so the signs of $\theta_\pm$ are determined by $H(\eta)$.

The null expansions are fundamental to provide a local definition of horizons in spherically symmetric dynamical spacetimes, based on the double-null foliation of $(\cM,g)$ provided by the vector fields \eqref{eq:null-vectors-FLRW} \cite{Hayward1994, Hayward1998, Ashtekar2003, Helou2015, Faraoni2011} (see also \cite{Giavoni2020} and references therein). 

Given a two-dimensional, compact spatial $\cS$ and a pair of null congruences orthogonal to $\cS$, then $\cS$ is said to be trapped if $\theta_+\theta_- \geqC 0$, otherwise untrapped if $\theta_+\theta_- \leqC 0$. In particular, $\cS$ is future trapped if ${\theta_\pm} \leqC 0$, while is past trapped if ${\theta_\pm} \geqC 0$. Moreover, $\cS$ is said to be a marginal surface if one of the two null expansions vanishes: either \emph{future marginally trapped} ($\theta_+ \eqC 0$) or \emph{past marginally trapped} ($\theta_- \eqC 0$). 

Based on this, a trapping horizon $\gH$ is the closure of a three-dimensional surface foliated by marginal surfaces: it is a future trapping horizon if $\theta_+ \eqH 0$ and $\theta_- \leqH 0$, whereas it is a past trapping horizon if $\theta_- \eqH 0$ and $\theta_+ \geqH 0$. Furthermore, denoting with $\cL_\pm$ the variation along the outgoing/ingoing null direction, a future trapping horizon is either outer or inner if respectively $\cL_- \theta_+ \leqH 0$ and $\cL_- \theta_+ \geqH 0$; similarly, a past trapping horizon is either outer or inner if respectively $\cL_+ \theta_- \leqH 0$ and $\cL_+ \theta_- \geqH 0$. While outer horizons usually cover black/white black holes, inner horizons are common in gravitational collapses and expanding/contracting universes.

Every marginal surface satisfies the marginality condition 
\be
\label{eqn:marginal-surf}
    h^{AB}\partial_A\mathcal{R}\,\partial_B\mathcal{R}=0,
\ee
because \Eq \eqref{eqn:theta-product} holds. Hence, the location of the trapping horizon is given by the three-dimensional hypersurface
\be
\label{eqn:general-marginality-MS}
	\gH = \left\{(p_\Gamma,\Omega) \in \cM: \quad \mathcal{R} - 2G m_{\mathrm{MS}} = 0 \right\}.
\ee
Classically, the null energy condition ensures that future outer trapping horizons are spacelike or null, whereas future inner trapping horizons are timelike or null. On the contrary, in the semiclassical regime that energy conditions may be violated by renormalized quantum stress-energy tensors \cite{Epstein:1965zza}, the causal character of trapping horizons must be determined directly from the geometry (from $H(\eta)$). In our case this is seen from the solutions of the semiclassical Einstein equation. 

In closed FLRW spacetimes, we are primarily interested in a contracting geometry, i.e., $H<0$, within the stellar region $0<\chi\leq\chi_0<\pi/2$. Here, $\theta_- < 0$, so the location of the trapping horizon is given by
\be
\label{eq:squared-horizon-condition}
    \theta_+ = 0 \qquad \Leftrightarrow \qquad H^2= \cot^2\chi.
\ee
Hence, the future marginality condition is given by 
\be 
\label{eqn:collapsing-marginality}
    H= - \cot\chi
\ee 
In this coordinate patch, the horizon is identified by
\be
\label{eqn:AH-general}
    \tan\chi_\gH = -\frac{1}{H}, \qquad \mathcal{R}_{\gH} = a \sin \chi_\gH = 
    \frac{a}{\sqrt{1+H^2}}.
\ee
Therefore, a comoving stellar surface
\be
    \Sigma:\quad \chi - \chi_0 = 0
\ee
with areal radius
\be
\label{eqn:OS-surface-radius}
    \mathcal{R}_\Sigma \doteq a\sin\chi_0.
\ee
becomes marginal precisely when $\chi_0 = \chi_\gH$, i.e., $H = -\cot\chi_0$. Thus, if we want to find when (and if) the stellar surface crosses the apparent horizon we need to solve the equation
\be
\label{eqn:conditionH}
    \cot^2 \chi_0 = H(\eta_*)^2 \,,
\ee
for $\eta_*$ the time of the crossing, where the function $H(\eta)$ is given by the solution of the (semiclassical) Einstein equations. Since Eq.~\eqref{eqn:conditionH} might not have a solution in general, the stellar surface might never cross the apparent horizon. For further details, see \cite{Bengtsson2013, Helou2017, Faraoni2011, Binetruy2015}.

\begin{remark}
All horizon statements above concern symmetry spheres and quasi-local trapping horizons~\cite{Hayward1994,Ashtekar2003,Buoninfante2025} associated with the specified interior. Because an event horizon refers to a global knowledge of the spacetime, establishing its existence and location requires characterising the full spacetime geometry, comprising both the interior and the exterior of the geometry. Moreover, in semiclassical gravity backreaction effects can make the trapped region compact or transient, due to non-classical effects such as evaporation and bounces, so that a global event horizon may never form even when local trapping horizons are present. This goes beyond the scope of this work. For recent developments on the semiclassical regularity of compact trapped regions, dynamical horizons, and inner extremality, see~\cite{Carballo-Rubio2026} and references therein.
\end{remark}

\subsection{The classical Oppenheimer--Snyder collapse}
\label{sec:classical-OS}

A spherically symmetric solution of Einstein equations describing an idealized gravitational collapse was found by Oppenheimer and Snyder (OS) in 1939 \cite{Oppenheimer1939} for an homogeneous spherical cloud of dust, namely a perfect fluid with homogeneous density $\varrho$ and zero pressure in the comoving coordinate system labeled by $u^\mu = \partial_\tau^\mu$:
\be
\label{eq:RW-metric-k}
    T_{\mu\nu} = \varrho u_\mu u_\nu \,.
\ee
The interior geometry is a portion of the closed FLRW spacetime introduced in Sec.~\ref{sec:closed-FLRW-geometry}, while the exterior is a
Schwarzschild spacetime.

Due to the form of $T_{\mu\nu}$, the classical OS model can be straightforwardly studied through the conservation equation $\nabla^\mu T_{\mu\nu} = 0$, which reads
\be
\label{eqn:conservation-OS}
     \varrho' + 3 H \varrho = 0,
\ee
and whose solution is
\be
    \varrho = \frac{C}{a(\eta)^3},
\ee
where $C$ is fixed by the initial data $(a_0,a'_0)$. To show this, consider the Einstein equation
\be
 G_{\mu\nu} = 8\pi G T_{\mu\nu} \,,
\ee
and take its $\eta\eta$-component
\be
    H^2 + 1 = \frac{8 \pi G}{3} a^2\varrho = \frac{8 \pi G C}{3 a} \,.
\ee
Fixing the initial data at $\eta = \eta_0$
\be
    a_0 \doteq a(\eta_0), \qquad H_0 \doteq \frac{a'_0}{a_0},
\ee
gives
\be
\label{eqn:C-constant}
    C = \frac{3 a_0}{8 \pi G} \left(1 + H_0^2 \right).
\ee
Denoting with
\be
   a_{\mathrm m} \doteq \frac{8\pi G}{3}C = a_0\left(1+H_0^2\right),
\ee
the maximum value attained by the scale factor along the corresponding cycloidal solution, we obtain 
\be
\label{eqn:FRW-motion-class}
    a(\eta) = \frac{a_{\mathrm m}}{2} \left[1 + \cos(\eta - \eta_{\mathrm m}) \right],
\ee
where $\eta_{\mathrm m} \doteq \eta_0+2\arctan H_0$ corresponds to the maximum expansion, at which $a=a_{\mathrm m}$ and $a'=0$. On the full cycloid $|\eta - \eta_m| < \pi$ we obtain 
\be
\label{eqn:branch-cycloid}
    H(\eta) = -\tan\left(\frac{\eta-\eta_{\mathrm m}}{2}\right),
\ee
so the shell-focusing singularity $a = 0$ is reached at
\be
    \eta_{\mathrm s} = \eta_{\mathrm m}+ \pi = \eta_0 + \pi + 2\arctan H_0.
\ee 
In the rest case $H_0 = 0$, the cycloid solution reduces to  
\be
    a(\eta) = \frac{a_0}{2} \left[1+\cos(\eta-\eta_0)\right],
\ee 
and therefore $\eta_0$ coincides with the beginning of collapse, with $a_{\mathrm m}=a_0$ and $\eta_{\mathrm m}=\eta_0$. Finally, in the classical OS model of pressureless dust collapse the Misner--Sharp mass \eqref{eqn:Misner-Sharp} of each comoving shell at fixed $\chi$ is constant along the evolution and reads
\be
    m_{\mathrm{MS}}(\eta,\chi) = \frac{a_{\mathrm m}}{2G}\sin^3\chi.
\ee

In the classical OS model, the stellar interior is matched across a timelike boundary $\Sigma$ to a Schwarzschild exterior, whose line element is
\be
\label{eqn:Schw}
    ds^2_{\text{sch}}= - f(r) \d t^2 + f(r)^{-1} \d r^2 + r^2 \d \Omega^2, \qquad f(r) = 1 - \frac{2G M_0}{r},
\ee
where $M_0$ is the mass of the star and $2G M_0$ is the Schwarzschild radius. The boundary is comoving in the interior coordinates $\Sigma: \chi=\chi_0$, $0<\chi_0< \pi/2$, with areal radius $\cR_\Sigma(\eta)$ increasing monotonically towards the boundary. 

The following proposition provides the explicit form of the Darmois--Israel junction conditions \cite{Darmois,Israel1966}
\be
    [h_{\mu\nu}]_\Sigma=0, \qquad [K_{\mu\nu}]_\Sigma=0
\ee
which govern the matching between interior and exterior. Here $h_{\mu\nu}$ and $K_{\mu\nu}$ are the metric and the extrinsic curvature of the matching hypersurface $\Sigma$ respectively. This matching is a well-known result in the literature and may be found, e.g., in \cite{Poisson2004,Khodabakhshi2025} (see also Gourgoulhon's lectures \cite{Gourgoulhon2026}).

\begin{proposition}
\label{prop:junctioncl}

Let a closed FLRW dust interior \eqref{eqn:RW-metric} be matched across the comoving surface $\Sigma = \{\chi = \chi_0 \}$, $0 < \chi_0 < \pi/2$, to a Schwarzschild exterior \eqref{eqn:Schw} of mass $M_0 > 0$. Let $\mathcal R_0 = \mathcal R_\Sigma(\eta_0)$ be the areal radius of the star at the initial time $\eta_0$, then 
\be
    \label{eqn:OS-mass-junction}
        m_{\mathrm{MS}}(\eta,\chi_0) = M_0 = \frac{a_0}{2G} \left(1+H_0^2\right) \sin^3\chi_0,
\ee
and
\be
\label{eqn:os-matching-data}
  a_0 = \frac{\mathcal R_0}{\sin\chi_0}, \qquad H_0=\pm\sqrt{\frac{2G M_0}{\mathcal R_0\sin^2\chi_0}-1},
\ee
where $H_0 < 0$ labels an initial contraction, while $H_0 > 0$ an initial expansion (followed by recollapse). Then the following facts hold.
\begin{enumerate}
    \item A future singularity occurs at $\eta_s = \eta_m + \pi$ for all initial data, both in the rest case $H_0 = 0$ and for initial contraction/expansion \eqref{eqn:os-matching-data}. 
    \item The maximum expansion occurs at $\eta_m = \eta_0 + 2\arctan H_0$ for a maximum radius $\mathcal R_{\max} = 2GM_0/\sin^2\chi_0 > 2GM_0$, with $\mathcal R_0\leq\mathcal R_{\max}$ (equality holds for $H_0=0$).
\end{enumerate}
\end{proposition}

\begin{proof}
Let $y^\mu=(\tau,\theta,\varphi)$ be intrinsic coordinates on $\Sigma$, with $\tau$ the proper time of a comoving surface observer. On the FLRW side,
$\chi = \chi_0$ and $\d\tau = a \d\eta$; in Schwarzschild coordinates, the same surface is given by $t = t_\Sigma(\tau)$ and $ r = r_\Sigma(\tau)$, with
$f(r)= 1- 2GM/r$, $f_\Sigma=f(r_\Sigma)$. The two induced line elements on the surface are
\be
    \d s^2_{\Sigma,\mathrm{in}} = -\d \tau^2 + \cR_\Sigma^2(\tau) \d\Omega_2^2, \qquad \d s^2_{\Sigma,\mathrm{out}} = \left( -f_\Sigma \dot{t}_\Sigma^2 + \frac{\dot r_\Sigma^2}{f_\Sigma} \right) \d\tau^2 + r_\Sigma^2 \d \Omega_2^2,
\ee
where dots denote the derivative with respect to $\tau$. The first junction condition corresponding to the angular and temporal components yields 
\be
  r_\Sigma = \cR_\Sigma = a \sin \chi_0, \qquad f_\Sigma \dot t_\Sigma^{2} -\frac{\dot r_\Sigma^{2}}{f_\Sigma} = 1.
\ee
To impose the second junction condition, we study the extrinsic curvature in the angular component, i.e., $K_{\vartheta\vartheta}= (1/2) n^\mu\partial_\mu g_{\vartheta\vartheta} = \cR n^\mu\partial_\mu \cR$. On the inside $n^{\mathrm{in}} = a^{-1}\partial_\chi$, while on the outside $n^{\mathrm{out}}_\mu=(-\dot r_\Sigma,\dot t_\Sigma,0,0)$. Thus,
\be
    K^{\mathrm{in}}_{\vartheta\vartheta}= \cR_\Sigma \cos\chi_0, \qquad K^{\mathrm{out}}_{\vartheta\vartheta} = \cR_\Sigma g^{r \nu} n^{\mathrm{out}}_\nu = \cR_\Sigma f_\Sigma \dot t_\Sigma,
\ee
and hence $f_\Sigma\dot t_\Sigma=\cos\chi_0$. The remaining components of the second junction condition imply that the surface follows a radial timelike geodesic of the Schwarzschild exterior. Thus, using $\dot{\cR}_\Sigma= H \sin\chi_0$ we obtain
\be
    1-\frac{2GM_0}{\cR_\Sigma} = \cos^2\chi_0 -\dot{\cR}_\Sigma^2 = 1- (1+H^2) \sin^2\chi_0,
\ee
which means that $2GM_0 = a(1+H^2)\sin^3\chi_0 = 2Gm_{\mathrm{MS}}(\eta,\chi_0)$, thus providing \Eq \eqref{eqn:os-matching-data} at $\eta_0$ (see also \cite{Khodabakhshi2025}). Finally, the statements about the maximum expansion follow directly from the form of the cycloid \eqref{eqn:FRW-motion-class} for $|\eta-\eta_m|<\pi$.
\end{proof}

\begin{figure}
\begin{subfigure}{0.45\textwidth}
\centering
\includegraphics[height=4.5cm]{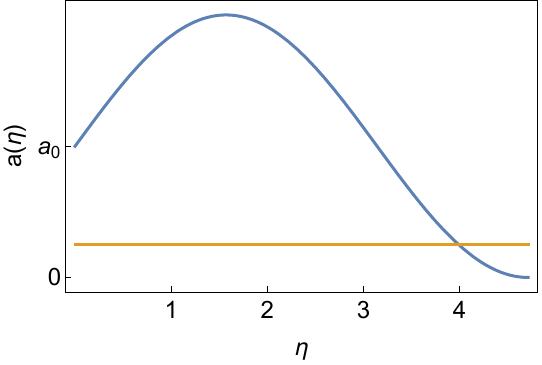}
\caption{Plot of the scale factor for $\mathcal{R}_0=2$, $d=1/2$ and $a_0'>0$. The orange line is $2GM_0=1$. The qualitative behavior of this model is the same for all parameters, terminating in a singularity.}
\end{subfigure}
\begin{subfigure}{0.45\textwidth}
\centering
\includegraphics[height=4.5cm]{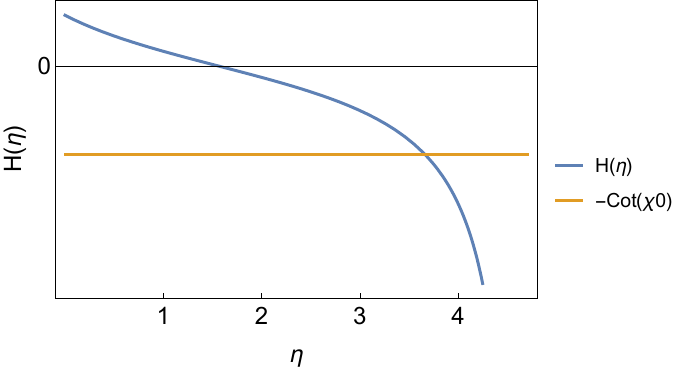}
\caption{Plot of the Hubble parameter for $\mathcal{R}_0=2$, $d=1/2$ and $a_0'>0$. It always crosses the future trapping horizon before terminating in a singularity.}
\end{subfigure}
\caption{Plots for the evolution in the OS model.}
\label{fig:clas}
\end{figure}

With the junction conditions of Proposition~\ref{prop:junctioncl} we have the solution of the scale factor \eqref{eqn:FRW-motion-class} in terms of $\cR_0, \chi_0, G$ and $M_0$. To illustrate the analysis we will use later for the semiclassical model we will plot this scale factor for different values of the parameter space.  First we fix $2GM_0 = 1$ so normalizing the initial gravitational radius to unity; we further parametrize the initial conditions in terms of the parameter
\be
    d \doteq \frac{\cR_0 \sin^2{\chi_0}}{2 G M} = \frac{1}{1 + H_0^2} \in (0,1] \,,
\ee
such that $d = 1$ labels the rest case $H_0 = 0$. As the initial radius of the star $\cR_0$ is not important for the dynamics of the collapse, we fix that to $\cR_0=2$. With those assumptions we only vary $d$ and have the plot of Fig.~\ref{fig:clas}

We now determine explicitly the marginally trapped surface in the stellar region $0<\chi\leq\chi_0<\pi/2$ and along the collapsing branch $H<0$, starting from the expansion parameters $\theta_\pm = 2/a \left( H \pm\cot\chi\right)$ \cite{Gourgoulhon2026,Bengtsson2013}. Recalling that in OS collapse
\be
     H(\eta) = -\tan\left(\frac{\eta-\eta_{\mathrm m}}{2}\right), \qquad \eta_{\mathrm m} = \eta_0 + 2\arctan H_0.
\ee
the marginality condition \eqref{eqn:collapsing-marginality} reads
\be
    \tan\left(\frac{\eta-\eta_{\mathrm m}}{2}\right) = \cot \chi = \tan \left( \frac{\pi}{2} - \chi \right)
\ee
on the collapsing branch 
\be
 0< \frac{\eta-\eta_{\mathrm m}}{2} < \frac{\pi}{2},
\ee
so the marginally trapped surface is given by
\be
\label{eqn:OS-AH-curve}
    \eta_{\gH}(\chi) = \eta_{\mathrm m}+\pi-2\chi = \eta_{\mathrm s}-2\chi, \qquad \eta_{\mathrm s} = \eta_{\mathrm m}+\pi = \eta_0+\pi+2\arctan H_0,
\ee
or equivalently by 
\be
\label{eqn:OS-AH-position}
    \gH : \chi_{\gH}(\eta) = \frac{\eta_{\mathrm s}-\eta}{2}.
\ee
This marginally trapped surface reaches $\chi = 0$ at the singularity $\eta = \eta_s$, while it intersects the stellar surface $\chi=\chi_0$ at
\be
\label{eqn:OS-crossing-time}
    \eta_* = \eta_{\mathrm s}-2\chi_0 = \eta_0 + \pi + 2\arctan H_0 - 2\chi_0.
\ee
In case of initial contraction $H_0 < 0$, the crossing takes place when
\be
\label{eqn:OS-crossing-delay}
    \eta_*-\eta_0 > 0 \qquad\Leftrightarrow\qquad H_0 > -\cot\chi_0 \qquad\Leftrightarrow\qquad  \frac{2GM}{\cR_0}<1
\ee
using \Eq \eqref{eqn:os-matching-data}. In particular, as $a(\eta_*) = a_{\mathrm m}\sin^2\chi_0$, it follows that the areal radius of the stellar surface at the crossing is equal to $R_\Sigma(\eta_*) = a_{\mathrm m}\sin^3\chi_0 = 2GM$ using the matching condition \eqref{eqn:OS-mass-junction}. Namely, 
the vanishing of the outgoing null expansion at the stellar surface agrees exactly with the crossing of the Schwarzschild radius.

Indeed, one can verify that the marginally trapped surface $\chi_\gH(\eta)$ where $\theta_+ \eqH 0$ is a timelike surface, defines a future inner horizon, and each surface satisfying $\chi_{\gH}(\eta) < \chi \leq \chi_0$ is a future trapped surface for $\eta > \eta_*$, because
\be
 \theta_\pm = \frac{2}{a} \left[-\tan\left(\frac{\eta-\eta_{\mathrm m}}{2}\right) \pm \cot\chi\right] < 0.
\ee
In particular, since in the classical case
\be
    H' = -\frac{1}{2} \sec^2\left(\frac{\eta-\eta_{\mathrm m}}{2}\right) = -\frac{1}{2} \csc^2\chi,
\ee
we obtain 
\be
    \cL_{\ell_-} \theta_+ \eqH \frac{2}{a^2} \left( H'+\csc^2\chi\right) = \frac{1}{a^2 \sin^2 \chi} > 0.
\ee

\begin{remark}
    The results derived here rely on the classical dust source, where the pressure vanishes; for this kind of source, the Misner--Sharp mass of every comoving shell is constant, and the stellar surface can be matched to a Schwarzschild exterior without a thin shell. On the contrary, we shall show that in our semiclassical model the renormalised quantum stress-energy tensor can generate an effective pressure and a dynamical Misner--Sharp mass; therefore, the property of horizon $\gH$ defined by the comoving shell $\chi_\gH$ shall depend crucially on the dynamics of the function $H(\eta)$, which is determined by the semiclassical Einstein equations.
\end{remark}

\section{The Semiclassical Model of Collapse}
\label{sec:semiclass-coll}

\subsection{The Scalar Klein--Gordon Field}
\label{subsec:KG}

In this paper we consider a real Klein--Gordon field satisfying
\be
\label{eqn:KG-closed}
    P\phi \doteq \left(-\Box+m^2+\xi R\right)\phi=0,
\ee
where $m\geq 0$ is the mass of the field, $\Box = g^{\mu\nu} \nabla_\mu\nabla_\nu$ is the d'Alembert operator on $(\cM,g)$, and $\xi\in\mathbb{R}$ labels the coupling of the field to the scalar curvature. The field can be quantized algebraically by introducing the CCR $*$-algebra of observables generated by the smeared fields $\phi(f)$
\be
    \phi(Pf)=0, \qquad \phi(f)^*=\phi(\overline f), \qquad [\phi(f),\phi(h)]=\mathrm{i}\Delta(f,h)\mathbb{1},
\ee
with $f,g \in \cC_0^\infty(\cM)$, where $\Delta$ denotes the causal propagator of $P$; see, e.g., \cite{Brunetti2015,Hack2016}.

A generic closed FLRW spacetime has topology $M = I \times\mathbb S^3$ and is globally hyperbolic, with each hypersurface $\{\eta\}\times \mathbb S^3$ providing a compact Cauchy surface. Hence, the algebraic quantization of the Klein--Gordon field is at disposal as in spatially flat FLRW spacetimes, taking into account that in spatial sections the continuous momentum integral is replaced by a discrete spectral spherical decomposition \cite{Luders1990, Junker2002, Olbermann2007}.

Let $\gamma_{ij}$ denote the metric of the unit three-sphere and let $Y_{kA}$ be an orthonormal basis of scalar harmonics satisfying
\be
\label{eqn:S3-harmonics}
    -\Delta_{\mathbb S^3}Y_{kA} = \left(k^2-1\right)Y_{kA}, \qquad k=1,2,\ldots, \qquad A=1,\ldots,k^2,
\ee
where $k^2$ is the degeneracy of the $k$-th eigenvalue. 

The general structure of such states on FLRW spacetimes in the framework of local and covariant quantum theories was characterized in \cite{Luders1990,Junker2002,Olbermann2007}. A pure homogeneous and isotropic quasifree state $\bm{\omega}$ is completely characterized by its two-point function $\omega_2(x',x)$ and it is described by assigning the same temporal mode $\chi_k$ to all harmonics in the $k$-th eigenspace:
\be
\label{eqn:field-mode-expansion}
    \phi(\eta,\mathbf{x}) = \frac{1}{a(\eta)} \sum_{k=1}^{\infty}\sum_{A=1}^{k^2} \left[\widehat a_{kA}\chi_k(\eta)Y_{kA}(\mathbf{x}) + \widehat a_{kA}^{\dagger}\overline{\chi_k(\eta)} \overline{Y_{kA}(\mathbf{x})}.
    \right].
\ee
The temporal modes satisfy
\be
\label{eqn:mode-equation-closed}
    \chi_k''+\Omega_k^2\chi_k=0, \qquad \Omega_k^2 = k^2 +a^2m^2 + \left(\xi-\frac16\right)a^2R,
\ee
together with the Wronskian normalization
\be
\label{eqn:Wronskian-closed}
    \chi_k\overline{\chi_k'} -\chi_k'\overline{\chi_k} = \mathrm{i}.
\ee
Thus, its two-point function takes the mode-sum form
\be
\label{eqn:HI-two-point-function}
    \omega_2(x,x') = \frac{1}{a(\eta)a(\eta')} \sum_{k=1}^{\infty}\sum_{A=1}^{k^2} \chi_k(\eta)\overline{\chi_k(\eta')} Y_{kA}(\mathbf{x})\overline{Y_{kA}(\mathbf{x}')}.
\ee
The choice of initial data for the modes, subject to \eqref{eqn:Wronskian-closed}, determines the state, and the choice of certain regularity conditions on the modes are needed to define local composite observables. The class of admissible homogeneous and isotropic states on closed FLRW backgrounds includes, e.g., adiabatic states of infinite order as well as the states of low energy constructed in \cite{Olbermann2007}, which satisfy the Hadamard
condition (see the next section). For the construction of adiabatic states on spacetimes with compact Cauchy surfaces, see \cite{Junker2002}. 

In the present work, no particular state-construction prescription is selected. Instead, a sufficiently regular homogeneous and isotropic state $\bm \omega$ is regarded as part of the semiclassical initial data. The quantum field theory is formulated on an auxiliary closed FLRW spacetime, while the observables relevant to the stellar model are localized in the interior region $0 \leq \chi < \chi_0$. Restricting $\omega$ to the subalgebra generated by these observables defines the interior quantum state used in our analysis. A complete description of semiclassical gravitational collapse would additionally require a quantum field theory and an admissible state on the matched interior–exterior spacetime, consistently accounting for field propagation and quantum correlations across the stellar surface $ \chi = \chi_0$, together with appropriate semiclassical junction conditions. Such a global construction lies outside the scope of the present work. For the massless, conformally coupled field considered below, homogeneity and isotropy constrain the state dependence of the interior renormalised stress-energy tensor to a radiation-like contribution parametrised by a constant (see Section \ref{sec:semiclass-collapse-conformal}). This allows us to investigate the interior semiclassical dynamics without explicitly constructing a global quantum state, although compatibility with an exterior solution remains a separate problem.

\subsection{The Renormalised Quantum Stress-Energy Tensor}
\label{subsec:RSET-closed-FLRW}

Local products of fields, such as $\phi^2$ and $T_{\mu\nu}$, have generally divergent expectations values due to the singular structure of $n$-point functions in the coinciding point limit, and thus must be regularised by a point-splitting (or normal-ordered) procedure \cite{Christensen1976,Christensen1978}. To this end, Hadamard states provide a preferred class of quantum states in which normal ordered fields have finite expectation values. In this class of states, the two-point functions fulfills the microlocal spectrum condition, or equivalently they share the same universal divergence, which must be subtracted before taking the coinciding point limit; furthermore, this procedure is local and covariant, because only local geometry enters in the construction of the subtraction; see \cite{Hollands2001, Hollands2002, Brunetti1995, Kay1988, Wald1977, Brunetti1999, Radzikowski1996}.

For a Hadamard states, the two-point function in a convex geodesic neighborhood $\mathcal{O}$ is given by
\be
\label{eqn:Hadamard-state}
    \omega_2(x,y) = \mathscr{H}_{0^+}(x,y) + \mathscr{W}_\omega(x,y) = \lim_{\epsilon \rightarrow 0^{+}} \mathscr{H}_{\varepsilon}(x,y) + \mathscr{W}_\omega(x,y)
\ee
in the sense of distributions, where
\be
 	\label{eqn:Hadamard-parametrix}
 	\mathscr{H}_{0^+} \doteq \frac{1}{8\pi^2} \lim_{\epsilon\to 0^+}\left(\frac{\mathsf{u}}{\sigma_\epsilon} + \mathsf{v}\log(\mu^2\sigma_\epsilon)\right),
\ee
denotes the Hadamard parametrix, i.e., the universal short-distance singularity fixed by the geometry and the Klein--Gordon operator; it is constructed out of $\sigma_\epsilon(x,y) = \sigma(x,y)+i \epsilon(t(x)-t(y))$, which defined by one half of the squared geodesic distance $\sigma(x,y)$ between $x,y$ and by an arbitrary time function $t$. Moreover, $\mathsf{u} \in C^\infty(\mathcal{M}^2)$ is the square root of the van Vleck-Morette determinant between the points $x$ and $y$, $\mathsf{v} \in C^\infty(\mathcal{M}^2)$ admits an asymptotic expansion of the form $\mathsf{v} = \sum_{n\geq 0} \mathsf{v}_n \sigma^{n}$. Finally, $\mu$ is a free regularization parameter having physical dimensions of a mass. On the other hand, $\mathscr{W}_\omega \in C^\infty(\mathcal{M}^2)$ is a smooth remainder and fully encodes the state-dependent part of $\omega_2$. When that regularization procedure is performed, 
$\mathscr{H}_{0^+}$ is subtracted from the two-point function before the coinciding point limit, and thus the finite expectation value of the Wick observable is entirely evaluated through $\mathscr{W}_\omega$ and its covariant derivatives.

Based on this, a local and covariant expression for the renormalized quantum stress-energy tensor as composite Wick observable may be achieved \cite{Wald1978, Hollands2004, Moretti2003}. Using the \textit{Synge’s bracket} notation for bitensors
\begin{equation}
    [\bm T] = [\bm T](x) \doteq \lim_{x' \to x} \bm T(x',x),
\end{equation}
the renormalised quantum stress-energy tensor evaluated in a Hadamard state $\bm{\omega}$ can be written as
\be
\label{eqn:RSET-gen}
 	\expvalom{T_{\mu\nu}} = [\cD_{\mu\nu}\mathscr{W}_\omega] + \frac{1}{4\pi^2} [\mathsf{v}_1] g_{\mu\nu} + c_1 m^4 g_{\mu\nu} + c_2 m^2 G_{\mu\nu} + \alpha I_{\mu\nu} + \beta J_{\mu\nu},
\ee
where $\cD_{\mu\nu}(x',x)$ is a prescribed bi-differential operator which is obtained by the classical definition of $T_{\mu\nu}$ and realises the point-splitting. In that expression, a quantum trace anomaly contribution depending on $[\mathsf{v}_1]$ must be added to obtain a covariantly conserved quantum stress-energy tensor, $\nabla^\mu \expvalom{T_{\mu\nu}} =0$. For Klein-Gordon scalar fields in curved spacetimes \cite{Wald1978,Decanini2008,Hack2016},
\bea
\label{eqn:vone-general}
    [\mathsf{v}_1] &=& \frac{m^4}{8} + \frac{(6\xi-1)m^2R}{24} +\frac{(6\xi-1)^2R^2}{288} + \frac{(1-5\xi)\Box R}{120} + \frac{R_{\mu\nu\rho\sigma}R^{\mu\nu\rho\sigma} - R_{\mu\nu}R^{\mu\nu}}{720}.
\eea
Finally the latter contributions correspond the finite renormalization freedoms of the renormalized quantum stress-energy classified according to local covariance, conservation and the appropriate scaling properties \cite{Hollands2001,Hollands2004,Hollands2004}. Here,
\begin{equations}
\label{eqn:I-J}
    I_{\mu\nu} &\doteq \frac{1}{\sqrt{-g}} \frac{\delta}{\delta g^{\mu\nu}} \int_\mathcal{M} R^2 \sqrt{-g} \, d^4 x  = -\frac{1}{2} g_{\mu\nu} R^2 + 2 R R_{\mu\nu} - 2 \nabla_\mu \nabla_\nu R + 2 g_{\mu\nu} \Box R \,,  \\
    J_{\mu\nu} &\doteq \frac{1}{\sqrt{-g}} \frac{\delta}{\delta g^{\mu\nu}} \int_\cM C_{\alpha\beta\gamma\delta} C^{\alpha\beta\gamma\delta} \sqrt{-g} \, d^4 x = 2 \left( 2 \nabla^\rho \nabla^\sigma + R^{\rho\sigma} \right) C_{\mu\rho\nu\sigma} \,,
\end{equations}
are local, covariantly conserved, higher-derivative tensors. Since FLRW spacetimes are conformally flat, the Weyl tensor vanishes, and thus only $I_{\mu\nu}$ remains; in particular, ${I^\varrho}_{\varrho} = 6 \Box R$. For closed FLRW spacetimes,
\bea
\label{eqn:BoxR}
    \Box R
    &=& \frac{6}{a^4} \left[ (2 + 6 H^2)H' - H'''\right] \nonumber \\
    &=& \frac{6\left(2a''-a^{(4)}\right)}{a^5}
    -\frac{36{a'}^2a''}{a^7}+ \frac{6}{a^6}\left(
        3{a''}^2-2{a'}^2+4a'a^{(3)}\right).
\eea
Moreover, on FLRW spacetimes any symmetric tensor can be decomposed with respect to the comoving unit vector field $u^\mu=a^{-1}\delta^\mu_\eta$ as
\be
\label{eqn:perfect-fluid}
    \cT_{\mu\nu} = \varrho u_\mu u_\nu + 2u_{(\mu}q_{\nu)} + p h_{\mu\nu} +\pi_{\mu\nu}
\ee
where $h_{\mu\nu} = g_{\mu\nu}+u_\mu u_\nu$, $q_\mu$ is spatial and $\pi_{\mu\nu}$ is spatial, symmetric and traceless. Moreover, at every point of a
spatial section invariance under the isotropy subgroup $\mathbf{SO}(3)$ implies $q_\mu=0$ and $\pi_{\mu\nu}=0$, while spatial homogeneity implies that
$\varrho$ and $p$ depend only on $\eta$ \cite{HawkingEllis}. Therefore, on a homogeneous and isotropic state $\omega$ which respects the symmetry of closed FLRW spacetimes, the renormalised quantum stress-energy tensor has perfect-fluid form
\be
\label{eqn:RSET-perfect-fluid}
    \expvalom{{T^\mu}_{\nu}} = \operatorname{diag}\left(-\expvalom{\varrho},\expvalom{p},\expvalom{p},\expvalom{p}\right),
\ee
where the renormalised energy density and pressure are defined as 
\bea
\label{eqn:rho-p-definitions}
    \expvalom{\varrho} &\doteq& -\expvalom{{T^\eta}_{\eta}} = \frac{1}{a^2}\expvalom{T_{\eta\eta}},  \\
    \expvalom{p} &\doteq& \frac{1}{3a^2}\gamma^{ij}\expvalom{T_{ij}} = \frac{1}{a^2}\expvalom{T_{\chi\chi}}.
\eea
Consequently, the conservation equation reduces to 
\be
\label{eqn:conservation-rho-p}
    \expvalom{\varrho}' + 3 H \left(\expvalom{\varrho} + \expvalom{p} \right) = 0.
\ee
Starting from \Eq \eqref{eqn:RSET-gen} and evaluating
\be 
    \left[{\cD^\rho}_{\rho}\mathscr{W}_\omega\right] = \left[3\left(\xi-\frac16\right)\Box-m^2 \right]\expvalom{{\phi^2}} - \frac{3}{4\pi^2} [\mathsf{v}_1],
\ee
where $\expvalom{{\phi^2}} (x) \doteq [\mathscr{W}_\omega](x)$, the trace
\be
\label{eqn:trace-pf}
\expvalom{{T^\rho}_{\rho}} = - \expvalom{\varrho} + 3\expvalom{p} 
\ee
reads as
\be
\label{eqn:trace}
    \expvalom{{T^\rho}_{\rho}} = \left[3\left(\xi-\frac16\right)\Box-m^2 \right]\expvalom{{\phi^2}} + \frac{1}{4\pi^2}[\mathsf{v}_1] + 4 c_1 m^4 -c_2 m^2 R + 6 \alpha \Box R.
\ee
For further details, see \cite{Moretti2003,Hack2016}. Actually, when the traced semiclassical Einstein equations $- R = 8 \pi G \expvalom{{T^\rho}_{\rho}}$ is taken into account, the contributions proportional to $m^4$ may be gathered into a single, free cosmological term which vanishes for massless fields, whereas the local contributions proportional to $m^2$ may be neglected after a suitable redefinition of the Newton constant $G$. Finally, the contributions proportional to $\Box R$ is determined by the remaining renormalisation freedom 
\be
\label{eq:gamma}
    \gamma \doteq 6 \alpha + \frac{1- 5\xi}{480 \pi^2}.
\ee
associated with the local $R^2$ counterterm defined by $\alpha I_{\mu\nu}$ in \Eq \eqref{eqn:RSET-gen}, which identifies the unique free, model-dependent quantum parameter for massless, conformally coupled quantum fields.

\subsection{Initial-value Problem of the Semiclassical Einstein--Klein--Gordon System}
\label{subsec:semiclassical-EKG-system}

The formulation of an initial-value problem of the semiclassical Einstein--Klein--Gordon system on globally hyperbolic spacetimes coupled to Hadamard states is generally highly non-trivial, due to the difficulties in providing a proper set of initial data for the coupled evolution \cite{Juarez-Aubry2023,Juarez-Aubry2024}. On the contrary, on more symmetric geometries such as FLRW spacetimes the prescription of finitely many geometric initial data on the scale factor is sufficient to formulate a well-posed Cauchy problem for both the quantum state and the background geometry. 

In this work, we proceed similarly to the spatially flat cosmological case studied in \cite{Meda2021a}; another approach to solving the semiclassical Einstein equation as an initial value problem in the same background geometry can be found in \cite{Gottschalk:2018kqt}. On closed FLRW spacetimes, the semiclassical Einstein--Klein--Gordon system for the couple $(g,\bm{\omega})$ can be formulated as the following system of equations
\be
\label{eqn:semiclassical-system}
    \begin{cases}
        -R(a,a'') = 8\pi G\expvalom{{T^\rho}_{\rho}} \left(a,a',a'',a^{(3)},a^{(4)}\right), \\[1ex]
        3\left(H_0^2+1\right) = 8\pi G a_0^2\expvalom{\varrho} \left(a_0,a_0',a_0'',a_0^{(3)}\right), \\[1ex]
        \nabla^\nu\expvalom{{T_{\nu\mu}}}=0.
    \end{cases}
\ee
On the one hand, the first equation is the traced semiclassical Einstein equation and plays the role of a dynamical second Friedmann equation for the scale factor $a(\eta)$. On the other hand, the first Friedmann equation is replaced by the $\eta\eta$-component of the semiclassical Einstein equations, which holds for all $\eta > \eta_0$ thanks to the conservation of the renormalized stress-energy tensor, together with the contracted Bianchi identity. Therefore, it plays the role of an energy constraint on the initial data. Since the traced equation generally contains derivatives of the scale factor up to fourth order for arbitrary values of $m$ and $\xi$, a strong formulation of the initial-value problem requires four geometric initial data
\be
\label{eqn:initial-data-a}
    \left(a_0,a_0',a_0'',a_0^{(3)}\right) \doteq \left(a(\eta_0),a'(\eta_0),a''(\eta_0),a^{(3)}(\eta_0)\right),
\ee
supplemented by initial conditions on the state $\bm \omega$, or equivalently on the modes $\chi_k(\eta)$. However, we shall see in the following section that in the massless, conformally coupled case it will be sufficient to fix an arbitrary constant $C_\omega$ to fully determine the state-dependent contributions in the renormalised quantum stress-energy tensor.

\medskip

The four geometric data defined in \Eq \eqref{eqn:initial-data-a} are not all regarded as independent physical inputs. Instead, we select them by requiring that the initial configuration resemble as closely as possible the homogeneous dust interior of the classical Oppenheimer--Snyder model, while imposing the
semiclassical constraint from the outset \cite{Oppenheimer1939}. Firstly, recall that $\chi=\chi_0$ denotes the comoving surface and $\cR_0$ the initial radius of the star; then
\be
\label{eqn:a0-initial-radius}
    a_0 = \frac{\mathcal{R}_0}{\sin\chi_0}.
\ee
Secondly, the first derivative $a_0'$ is fixed by prescribing the initial Misner--Sharp energy \eqref{eqn:Misner-Sharp} of the stellar interior. Denoting with
\be
\label{eqn:initial-MS-energy}
    M_0 = \frac{a_0\sin^3\chi_0}{2G}  \left( 1 + H_0^2 \right)
\ee
the initial Misner--Sharp energy at $\chi=\chi_0$ modeling the initial mass of the star, we obtain
\be
\label{eqn:a0prime-MS-energy}
    a_0' = \pm \frac{\mathcal{R}_0}{\sin\chi_0} \sqrt{\frac{2G M_0}{a_0 \sin^3 \chi_0} -1},
\ee
where the collapsing branch is selected by choosing the negative root. Thus, $a_0$ and $a_0'$ are freely initial data completely specified through the two macroscopic initial quantities $\cR_0$ and $M_0$.

Motivated by the classical Oppenheimer--Snyder model, to fix the second derivative we impose that the total renormalized pressure
vanish at the initial time,
\be
\label{eqn:initial-zero-pressure}
    \expvalom{p}(\eta_0)=0 \,.
\ee
Namely, we shall assume in our model that the initial configuration of the collapse corresponds to a dust-like configuration (similar motivations in the choice of initial conditions for homogeneous dust collapses were taken in the semiclassical model described in \cite{Melella2025} and in the quadratic gravity model \cite{Buoninfante2025}). On the other hand, we shall not constraint further the renormalised pressure, allowing that the semiclassical evolution may generate a non-vanishing effective pressure for $\eta>\eta_0$. Hence, on a solution of the semiclassical Einstein equations we obtain
\be
\label{eqn:press}
    8\pi G\expvalom{p} ={G^\chi}_{\chi} = -\frac{1}{a^2} \left(2\frac{a''}{a} - H^2 + 1\right),
\ee
and thus
\be
\label{eqn:a0second-zero-pressure}
    \frac{a_0''}{a_0} = \frac{H_0^2-1}{2}, \qquad \Leftrightarrow\qquad H_0' = -  \frac{1+H_0^2}{2}.
\ee
Finally, the $\eta \eta$-component of the semiclassical Einstein equations becomes the constraint fixing the last initial datum $a_0^{(3)}$. We shall see that in the rest case $a_0'=0$, the dependence of the energy constraint on $a_0^{(3)}$ degenerates into a compatibility condition between $a_0$ and $\gamma$; such a special case must be therefore analyzed separately, and shall not be included in the generic prescription above.

\begin{remark}
    The initial zero-pressure condition should not be interpreted as a junction condition derived by matching the interior to a Schwarzschild exterior. Such a matching would not be self-consistent at the semiclassical level, because Schwarzschild spacetime is not a solution of the semiclassical Einstein equations as classical vacuum solution, so incompatible with a non-vanishing renormalised quantum stress-energy tensor. For instance, in the massless, conformally coupled case, the vanishing Ricci scalar is incompatible with the quantum trace \eqref{eqn:trace}, which contains a non-vanishing, state-independent trace anomaly \cite{ChristensenFulling}. For this reason, we do not assume a specific semiclassical exterior in the present model. Still, the closed FLRW geometry shall be interpreted as the stellar interior, where the surface $\chi=\chi_0$ identifies its finite comoving portion as stellar boundary, while the intrinsic quasi-local energy $M_0$ given in \Eq \eqref{eqn:initial-MS-energy} as the initial mass of the star. For a semiclassical analysis that involves quantum matter field in the stellar interior and discuss also the exterior geometry, see \cite{Tippett2011}.
\end{remark}

\section{Massless, Conformally Coupled Matter Collapse}
\label{sec:semiclass-collapse-conformal}

\subsection{The Renormalised Conformal Quantum Stress-Energy Tensor}

In the general massive or non-conformally coupled case, the analysis of the system of equations \eqref{eqn:semiclassical-system} is extremely complicated due to the finite state-dependent contributions to $\expvalom{{\phi^2}}$ and $\expvalom{\varrho}$, which are given by nontrivial renormalized mode sums and normally have to be evaluated numerically \cite{Parker1974, Fulling1974a, Fulling1974b, Anderson1987, Anderson1999, Gao2023} (see also \cite{Meda2021a} for the spatially flat FLRW case).

On the contrary, the massless conformally coupled theory is substantially simpler, because the renormalised quantum stress-energy tensor can be analytically evaluated starting from its trace \eqref{eqn:trace}, which reduces to 
\be
\label{eqn:trace-conf}
    \expvalom{{T^\rho}_{\rho}}^{(\mathrm{cf})} = \cA[g] + \gamma \Box R,
\ee
when $m=0$ and $\xi=1/6$. Here,
\bea
\label{eqn:trace-anomaly}
    \mathcal{A}[g] &\doteq& \frac{1}{2880\pi^2}\left(R_{\mu\nu\rho\sigma}R^{\mu\nu\rho\sigma} - R_{\mu\nu}R^{\mu\nu} \right) =
   -\frac{1}{240\pi^2a^4} \left(1+H^2\right)H'
    \nonumber\\
    &=&  \frac{1}{240\pi^2a^8} \left(a^2+{a'}^2\right) \left({a'}^2-aa''\right).
\eea
denotes the effective trace anomaly, while
\be
\label{}
    \gamma = 6 \alpha + \frac{1}{2880\pi^2} \in \mathbb{R}
\ee
is the unique renormalisation freedom of the model. Therefore, recalling \Eqs \eqref{eqn:Ricci}, \eqref{eqn:BoxR}, the traced semiclassical Einstein equation of the system \eqref{eqn:semiclassical-system} provides the following higher-order ODE for $a(\eta)$,
\bea
\label{eqn:trace-eq-massless}
    &-&\frac{6 (8 \pi G)^{-1}}{a^2} \left(\frac{a''}{a} + 1 \right)= \frac{1}{240\pi^2 a^8} \left(a^2+ a'^2 \right) \left({a'}^2 - a a'' \right) \nonumber \\
    &+& \gamma \bigg(\frac{6 \left(2 a''-a^{(4)}\right)}{a^5} - \frac{36 {a'}^2 a''}{a^7} + \frac{6 \left(3 {a''}^2 - 2{a'}^2 + 4 a' a^{(3)}\right)}{a^6}\bigg)  \,.
\eea
As expected, for non-vanishing $\gamma$ it involves fourth-order derivatives of $a(\eta)$, and hence all the four initial data given in \Eq \eqref{eqn:initial-data-a} are needed. On the other hand, in the absence of state-dependent contributions one can isolate the higher-order derivative $a^{(4)}$ straightforwardly, i.e., in normal form, and thus formulate a well-posed initial-value problem. We shall prove this statement in Section \ref{sec:Cauchy}. 

Through the trace \eqref{eqn:trace-conf}, the evaluation of the renormalised conformal quantum stress-energy tensor can be obtained through the combination of the conservation equation and the definition of perfect fluid \eqref{eqn:trace-pf} \cite{Bunch1977, Davies1977, Brown1977, Wald1978, Gao2023}.

\begin{proposition}
\label{prop:RSET-reconstruction}
    Let $(\cM,g)$ be a four-dimensional closed FLRW spacetime \eqref{eqn:RW-metric} in conformal coordinates $(\eta,\chi,\Omega)$, with scale factor $a(\eta) \in C^4(I_\eta)$, and $I_\eta \subset \mathbb{R}$. Let $\bm{\omega}$ be 
    a (sufficiently regular) homogeneous and isotropic state on $(\cM,g)$ of a massless, conformally coupled scalar field $\phi$, $m= 0$, $\xi = 1/6$. There exists a constant $C_\omega \in \mathbb{R}$ such that 
    \be
    \label{eqn:RSET-ml-conf}
    \expvalom{{T_{\mu\nu}}}^{(\mathrm{cf})} = - \frac{1}{2880\pi^2}H_{\mu\nu}^{(3)} + \frac{\gamma}{6} I_{\mu\nu}
        + \frac{C_\omega}{a^4} \left(u_\mu u_\nu + \frac{1}{3} h_{\mu\nu} \right),
    \ee
where $u^\mu=a^{-1}\delta^\mu_\eta$, $h_{\mu\nu} = g_{\mu\nu} + u_\mu u_\nu$, and 
\be
\label{eqn:H3-definition}
    H_{\mu\nu}^{(3)} \doteq {R_\mu}^{\rho}R_{\rho\nu}
    - \frac{2}{3}R R_{\mu\nu} -\frac{1}{2} g_{\mu\nu} R_{\rho\sigma}R^{\rho\sigma} + \frac{1}{4} g_{\mu\nu}R^2.
\ee
is covariantly conserved in conformally flat spacetime ($C_{\mu\nu\rho\sigma} = 0$). In particular,
\be
\label{eqn:rho}
     \expvalom{\varrho} = \frac{(1+ H^2)^2}{960\pi^2 a^4} + \frac{\gamma}{6 a^2} I_{\eta\eta} + \frac{C_\omega}{a^4}, 
\ee
and 
\be 
\label{eqn:pressure}
    \expvalom{p} = \frac{\left(1+ H^2\right)\left(1+ H^2 - 4 H' \right)}{2880\pi^2 a^4} + \frac{\gamma}{6 a^2} I_{\chi\chi} + \frac{C_\omega}{3 a^4}
\ee
where
\bea
\label{eqn:Ieta}
    I_{\eta\eta} &=& \frac{18}{a^2} \left(1 - 2 H^2 - 3H^4 - {H'}^2 + 2 H H'' \right), \nonumber \\ 
    &=& \frac{18}{a^5} \left(a^3 - 2a {a'}^2 - a {a''}^2 + 2 a a' a^{(3)} - 4 {a'}^2 a'' \right).
\eea
and
\bea
\label{eqn:Ichi}
    I_{\chi\chi} &=& \frac{6}{a^2} \left(1 - 2 H^2 - 3H^4 - {H'}^2 + 2 H H'' - 2 H''' + 4 \left(1 + 3 H^2 \right)H' \right), \nonumber \\ 
    &=& \frac{6}{a^2} \left(1 - \frac{6 {a'}^2}{a^2} + \frac{4 a''}{a} + \frac{5 {a''}^2}{a^2} + \frac{10 a' a'''}{a^2} - \frac{16 {a'}^2 a''}{a^3} - \frac{2 a^{(4)}}{a} \right).
\eea
\end{proposition}

\begin{proof}
The computation of the renormalised quantum stress-energy tensor may start by evaluating the energy density $\expvalom{\varrho}$ using the conservation equation \eqref{eqn:conservation-rho-p} and the definition of the pressure of a perfect fluid
\be
\label{eqn:p-from-trace}
\expvalom{p} = \frac{1}{3} \left(\expvalom{{T^\rho}_{\rho}} + \expvalom{\varrho} \right).
\ee
We obtain that

\be
\label{eqn:continuity-with-trace}
    \expvalom{\varrho}' + 4 H \expvalom{\varrho} + H \expvalom{{T^\rho}_{\rho}} =0,
\ee
or, equivalently,
\be
\label{eqn:a4rho-equation}
    \frac{\d }{\d \eta} \left(a^4\expvalom{\varrho} \right) =
    -a^4 H \expvalom{{T^\rho}_{\rho}}.
\ee
Integrating the latter equation and recalling \Eq \eqref{eqn:trace-conf}, the renormalised energy density can be decomposed as
\be
    \expvalom{\varrho} = \expvalom{\varrho}^{(\cA)} +    \expvalom{\varrho}^{(\gamma)} + \frac{C_\omega}{a^4},
\ee
where the last term depending on $C_\omega \in \mathbb{R}$ is the general solution of the homogeneous equation associated to \Eq \eqref{eqn:a4rho-equation}. The first contribution can be obtained straightforwardly after noting that
\be
    -a^4 H \cA[g] = \frac{\d }{\d \eta} \left(\frac{\left(1+H^2\right)^2}
    {960\pi^2} \right),
\ee
which yields
\be 
\label{eqn:rho-anomalous}
    \expvalom{\varrho}^{(\cA)} = \frac{\left(1+H^2\right)^2}   {960\pi^2a^4} \,.
\ee
On the other hand, the second contribution is depending on the renormalisation freedom, and thus should arise from the unique contribution that appear in the renormalisation freedom of $\expvalom{\varrho}$ encoded by $I_{\mu\nu}$ (see \Eq \eqref{eqn:RSET-gen}). Since
\be
    \nabla^\mu I_{\mu\nu} = 0, \qquad {I^\mu}_{\mu}=6\Box R,
\ee
then
\be
    \frac{\d}{\d \eta} \left( \frac{a^2}{6} I_{\eta\eta} \right) = - a^4 H \Box R,
\ee
and hence
\be
\frac{\d }{\d \eta} \left(a^4\expvalom{\varrho}^{(\gamma)} \right) = - \gamma a^4 H \Box R = \gamma \frac{\d}{\d \eta} \left( \frac{a^2}{6} I_{\eta\eta} \right).
\ee
Therefore,
\be 
\label{eqn:rho-gamma}
    \expvalom{\varrho}^{(\gamma)} = \frac{\gamma}{6a^2}I_{\eta\eta},
\ee
and thus \Eq \eqref{eqn:rho} holds. Hence, \Eq \eqref{eqn:pressure} holds as well by using \Eq \eqref{eqn:p-from-trace}, that reads
\be
 - \expvalom{\varrho} + 3 \expvalom{p} = - \frac{(1 + H^2)H'}{240\pi^2 a^4} + \gamma \Box R,
\ee
and provides
\be
  \expvalom{p} = \frac{\left(1+ H^2\right)\left( 1+ H^2 - 4 H' \right)}{2880\pi^2 a^4} + \frac{\gamma}{3} \left( \frac{1}{6 a^2} I_{\eta\eta} + \Box R \right) + \frac{C_\omega}{3 a^4},
\ee
which corresponds to the desired result after using 
\be
    {I^\mu}_{\mu}= 6\Box R = \frac{1}{a^2} \left( - I_{\eta\eta} + 3 I_{\chi\chi} \right). 
\ee

It remains to show that the energy density reconstructed above uniquely determines the renormalised quantum stress-energy tensor given in \Eq \eqref{eqn:RSET-ml-conf}. Preliminarily, let us analyze the homogeneous contribution depending on $C_\omega$. Since it has energy density
\be
    \expvalom{\varrho}^{(C)} = \frac{C_\omega}{a^4}
\ee
and does not contribute to the trace $\expvalom{{T^\rho}_{\rho}}$, its pressure is
\be
    \expvalom{p}^{(C)} = \frac{1}{3}\expvalom{\varrho}^{(C)} = \frac{C_\omega}{3a^4}.
\ee
It therefore gives
\be
    \expvalom{T_{\mu\nu}}^{(C)} = \frac{C_\omega}{a^4} \left(u_\mu u_\nu+\frac{1}{3}h_{\mu\nu}\right).
\ee
Moreover, within the class of homogeneous and isotropic states the renormalised quantum stress-energy is modeled by a perfect fluid, so it fulfills the following decomposition 
\be
\label{eqn:pf}
    \cT_{\mu\nu} = \varrho u_\mu u_\nu + \frac{1}{3} \left({\cT^\rho}_{\rho} +  \varrho \right) h_{\mu\nu},
\ee
and hence it is completely characterised by its renormalised energy density and trace (see Section \ref{subsec:RSET-closed-FLRW}). In our case, the trace \eqref{eqn:trace-conf} and the energy density \eqref{eqn:rho} may be written in terms of the homogeneous and isotropic tensors $I_{\mu\nu}$ and  $H_{\mu\nu}^{(3)}$ given in \Eq \eqref{eqn:H3-definition}, because 
\be
    -\frac{1}{2880\pi^2} {H^{(3)\mu}}_{\mu} = \mathcal{A}[g], 
\ee
and
\be
    \expvalom{\varrho}^{(\cA)} = - \frac{1}{2880\pi^2 a^2} H_{\eta\eta}^{(3)}, \qquad H_{\eta\eta}^{(3)} = -\frac{3}{a^2} \left( 1 + H^2 \right)^2.
\ee
Furthermore, the pressure given in \Eq \eqref{eqn:p-from-trace} reads
\be
\label{eq:p-anomalous}
    \expvalom{p}^{(\cA)} = \frac{1}{2880\pi^2a^4} \left(1+H^2\right)
        \left(1+H^2-4H'\right),
\ee
that is precisely the spatial component of the tensor $-H_{\mu\nu}^{(3)}/(2880\pi^2)$. Therefore, the renormalised quantum stress-energy tensor can be written as
\bea
    \expvalom{{T_{\mu\nu}}}^{(\mathrm{cf})} &=& \left[\expvalom{\varrho}^{(\cA)} u_\mu u_\nu + \frac{1}{3} \left(\cA[g] + \expvalom{\varrho}^{(\cA)}\right) h_{\mu\nu}\right] \nonumber \\
    &+& \left[\expvalom{\varrho}^{(\gamma)} u_\mu u_\nu + \frac{1}{3} \left(\gamma \Box R + \expvalom{\varrho}^{(\gamma)}\right) h_{\mu\nu}\right] + \frac{C_\omega}{a^4} \left(u_\mu u_\nu + \frac{1}{3} h_{\mu\nu} \right).
\eea
Thus, \Eq \eqref{eqn:RSET-ml-conf} holds because the first and the second contributions in square brackets has the same energy density and trace as $-H_{\mu\nu}^{(3)}/(2880\pi^2)$ and $\gamma I_{\mu\nu}/6$, respectively, so they must coincide by the uniqueness of the decomposition \eqref{eqn:pf}.
\end{proof}

The tensorial part of $\expvalom{{T_{\mu\nu}}}^{(\mathrm{cf})}$ depending on the free integration constant $C_\omega$ indicates that the trace equation and the conservation equation do not determine the traceless, conserved part of the expectation value completely, but an additional quantum contribution depending on the choice of the homogeneous and isotropic state $\bm{\omega}$ still remains; indeed, this is indistinguishable, at the level of the semiclassical Einstein equations, from a classical radiation fluid with energy density $\varrho=C_\omega/a^4$ and pressure $p=\varrho/3$. From now on, we shall set $C_\omega = 0$, which corresponds to select the conformal vacuum state defined by the modes
\be
\label{eqn:conf-vacu}
    \chi^0_k(\eta) \doteq \frac{1}{\sqrt{2k}} \e^{- i k \eta}
\ee
as reference state \cite{Gao2023}. On the contrary, a non-vanishing $C_\omega > 0$ measures the radiation-like quantum contribution of a generic homogeneous and isotropic state relative to that conformal vacuum.

\begin{remark}
    \label{rem:static-limit}
    The coefficient $\alpha\in\mathbb{R}$ that is hidden in the definition of $\gamma$, see \Eq \eqref{eq:gamma}, depends on the renormalisation scheme. Through $\alpha$ we can compare our definition of the renormalised energy density $\expvalom{\varrho}$ with the one provided by Sanders on the ground states of the Einstein static universe, see \cite[Section~4]{Sanders2022}. In that case
    \be
    \label{eqn:Sanders}
        \expvalom{\varrho}^{(\text{Sa})} = \frac{1}{a^4} \left( \frac{1}{480\pi^2} + 18 \tilde{\alpha} \right), \qquad a \in \mathbb{R}^+.
    \ee
    Actually, \Eq \eqref{eqn:Sanders} includes the finite curvature counterterms by means of the contribution depending on $\tilde{\alpha} \in \mathbb{R}$, that is obtained as linear combination of the finite renormalisation freedoms defined in \cite{Sanders2022}. In our case, setting $C_{\omega}=0$ we obtain in the Einstein-static limit $a(\eta) \to a\in\mathbb{R}^{+}$ 
    \be
        \expvalom{\varrho} \to \frac{1}{a^4} \left( \frac{1}{480\pi^2} + 18 {\alpha} \right),
    \ee
    and consequently we can identify $\alpha = \tilde{\alpha}$. Thus, our renormalisation scheme incorporates the non-vanishing energy density contribution found in \cite{Sanders2022} for that class of ground states. 
\end{remark}

\subsection{Local and Maximal Solutions}
\label{sec:Cauchy}

In this section, we state the initial-value problem for the Einstein-Klein-Gordon system \eqref{eqn:semiclassical-system} for massless, conformally coupled matter collapses. Similarly as made in \cite{Meda2021a} in the cosmological setting, we need to specify the form of the initial data that fulfill the energy constraint at initial time and are compatible with the evolution.

\begin{definition}[Compatible initial data] Consider a closed FLRW spacetime, whose scale factor $a(\eta)$, $\eta \in [\eta_0,\eta_1] \subset \mathbb{R}$ is characterized by the initial conditions \eqref{eqn:initial-data-a} fixed at $\eta = \eta_0$ with $a_0 > 0$. Let $\bm \omega$ the conformal vacuum state defined by the initial data  
\be
\label{eqn:conf-vacu-data}
    \chi^0_k(\eta_0) \doteq \frac{e^{-i k \eta_0}}{\sqrt{2k}}, \qquad  {\chi^0_k}'(\eta_0) \doteq -i k \chi^0_k(\eta_0),
\ee
such that $C_\omega = 0$. Denote with $z(\eta) \doteq (a(\eta),H(\eta),H'(\eta),H''(\eta))$ the geometric jet of the problem. We say that the initial jet $z_0 \doteq (a_0,H_0,H_0',H''_0)$ is compatible with the initial conditions \eqref{eqn:initial-data-a} if the initial constraint 
\be
\label{eqn:energyconst-C}
  \cC(z) \doteq 3 a^2 (1+H^2) - 8\pi G a^4 \expvalom{\varrho}(z)     
\ee
is satisfied at $\eta = \eta_0$, i.e., $\cC(z_0) = 0$.
\end{definition}

In the generic case, i.e., for non-vanishing $\gamma$ and outside the special rest case $a_0' = 0$, the energy constraint $\cC(z_0)$ at initial time fixes the value of the fourth initial data $H_0''$ as
\be
\label{eqn:00-eta0}
\begin{aligned}[b]
    \frac{a^{(3)}_0}{a_0}
    &= \frac{a_0}{2a'_0}\biggl\{ \frac{a_0^2}{24\pi G\gamma} \biggl[ 3\left(1+\frac{{a'_0}^2}{a_0^2}\right)
    -\frac{G}{120\pi a_0^2} \left(1+\frac{{a'_0}^2}{a_0^2}\right)^2
    \biggr] \\[4pt]
    &\hphantom{=\frac{a_0}{2a'_0}\biggl\{} -1 +2\frac{{a'_0}^2}{a_0^2} + \frac{{a''_0}^2}{a_0^2} + 4\frac{{a'_0}^2a''_0}{a_0^3} \biggr\}.
\end{aligned}
\ee

For the scope of our analysis, we can also formulate the initial data in terms of the parameters of the collapsing star.
 
\begin{definition}[Stellar initial data] Let $\cR_0 > 0$ and $M_0 > 0$ be the initial radius and mass of the star, respectively, and $\chi_0 \in (0,\pi/2)$ the comoving location of the stellar surface; set 
\be
    d = \frac{\cR_0 \sin^2{\chi_0}}{2 G M_0} \in (0,1].
\ee
We say that $z_0$ is a compatible initial data with vanishing pressure, see \Eq \eqref{eqn:initial-zero-pressure}, if
\blea
    a_0 &=& \frac{\cR_0}{\sin \chi_0}, \label{eqn:initial-data} \\
    H_0 &=& \pm \sqrt{\frac{1}{d} -1} \label{eqn:initial-data-0}, \\
    H'_0 &=& -\frac{1}{2d} \label{eqn:initial-data-00}, \\
    H''_0 &=& \frac{\cC\left(a_0,H_0,H'_0,0\right)}{48\pi G \gamma H_0} \label{eqn:initial-data-000},
\elea
for $d \neq 1$ (the value $d = 1$ labels the rest case $H_0 = 0$). The initial data for $H''_0$ corresponds to \Eq \eqref{eqn:00-eta0}, and it is obtained by the definition of the energy constraint \eqref{eqn:energyconst-C} using that $\cC\left(a_0,H_0,H'_0,v\right) = \cC\left(a_0,H_0,H'_0,0\right) - 48 \pi G v \gamma H$ and $\cC(z_0) = 0$.
\end{definition}

The well-posedness of the Cauchy problem for local and global maximal solutions of the system \eqref{eqn:semiclassical-system} can be thus obtained by employing standard results about ordinary differential equation and geometric flows on $\mathbb{R}^n$, see e.g., \cite[Chapter~2]{Teschl2012ordinary} and \cite[Chapter~9]{Lee2003introduction}, after rewriting that system as first-order Cauchy problem with respect a smooth vector field on $\mathcal U = (0,\infty) \times \mathbb R^3 \subset \mathbb R^4$.

\begin{theorem}[Local Existence and Uniqueness]
\label{theo:local}
    Consider a massless, conformally coupled scalar field on the closed FLRW interior with $\gamma \neq 0$. Let $z_0$ be the initial jet of stellar initial data that is compatible with the conformal vacuum state $\bm \omega$ and the energy constraint $\cC(z_0) = 0$ given at $\eta_0$, with $\cR_0 > 0$, $M_0 > 0$, and $\chi_0 \in (0,\pi/2)$. There exists a non-empty interval $J = [\eta_0,\eta_0 + \delta]$ such that, for sufficiently small $\delta > 0$, a unique solution $a(\eta)$ of the initial-value problem \eqref{eqn:semiclassical-system} exists that depends smoothly on $z_0$. Furthermore, the energy constraint $\cC(z)$ is conserved throughout $J$.
\end{theorem}

\begin{proof}
    For fixed $\gamma \neq 0$, consider the following vector field on $\mathcal U = (0,\infty) \times \mathbb R^3  \subset \mathbb R^4$,
    \be
    \label{eqn:field-Cauchy}
    X_\gamma (a,h,u,v) \doteq 
        \begin{pmatrix}
            a h \\
            u \\
            v \\
            \left( 2 + 6 h^2 - \frac{1+ h^2}{1440 \pi^2 \gamma} \right) u + \frac{a^2}{8\pi G \gamma} \left( 1 + h^2 + u \right) 
        \end{pmatrix},
    \ee
    where the last component corresponds to the trace equation \eqref{eqn:trace-eq-massless} viewed as an equation for $v'$ corresponding to $H'''$, 
    \[
        H''' = \left( 2 + 6 H^2 - \frac{1+ H^2}{1440 \pi^2 \gamma} \right) H' + \frac{a^2}{8\pi G \gamma} \left( 1 + H^2 + H' \right). 
    \]
    Then the system \eqref{eqn:semiclassical-system} can be written as a first-order autonomous Cauchy problem for the jet $z(\eta)=(a(\eta),H(\eta),H'(\eta),H''(\eta))$, 
    \be
    \label{eqn:Cauchy}
        \frac{\d z(\eta)}{\d \eta} = X_\gamma(z(\eta)), \qquad z(\eta_0) = z_0, \qquad \cC(z_0) = 0.
    \ee
    Since the right-hand side is polynomial in $z$, the vector field is smooth and locally Lipschitz on $\mathcal U$ for every $H$, and thus the Picard-Lindel\"{o}f theorem ensures a unique local solution $z(\eta)$ that depends smoothly on the initial jet $z_0$ (see \cite[Theorem~2.2,~2.10]{Teschl2012ordinary}).

    To see that the energy constraint is covariantly conserved on the integral lines of $X_\gamma$, it is sufficient to evaluate
    \[
    (8 \pi G a^4 \expvalom{\varrho})' = - 8\pi G a^4 H  \expvalom{{T_\varrho}^\varrho} = a^4 H R = 6 a^2 H(1+ H^2 + H') = \left( 3 a^2(1+H^2) \right)'.
    \]
    thus obtaining $\cC(z(\eta)) = \cC(z_0) = 0$ throughout $J$. In particular, the local flow governing the evolution is the restriction of $X_\gamma$ to $\cC^{-1}(0)$, where the inverse is well-defined because $\partial_a \cC(z) = 6 a (1 + H^2)  > 0$ on $J$.
\end{proof}

\begin{theorem}[Global Existence and Uniqueness]
    \label{theo:global}
    Assume that the local existence and uniqueness theorem \ref{theo:local} holds. Then there exists a unique maximal
    solution $z(\eta)$ on some maximal open interval $I_{\rm max} = (\eta_-,\eta_+)$, with $\eta_0 \in I_{\rm max}$.
    
    Moreover, if $\tilde z$ is another solution of that initial-value problem on some open set $\tilde I$ containing $\eta_0$, then $\tilde I \subset I_{\rm max}$ and $\tilde z(\eta) = z(\eta)$ for all $\eta \in \tilde I$. About the stellar evolution, where $\tilde I = I_+ \doteq [\eta_0, \eta_+)$, if $\eta_+ < \infty$, then 
    \be
    \label{eqn:sup-H}
        \lim_{\eta \uparrow \eta_+} \sup |H(\eta)| = +\infty.
    \ee
    
\end{theorem}

\begin{proof}
    The proof of the maximality  result can be obtained by following the construction given, e.g., in \cite[Theorem~2.13]{Teschl2012ordinary}.  

    Assume now that $H(\eta)$ is bounded in $I_+=[\eta_0,\eta_+)$ for finite $\eta_+$ with respect to the $L_\infty$ norm, i.e., $\|H\|_\infty \doteq \sup_{\eta \in I_+} |H(\eta)| < + \infty$. Using Gr\"{o}nwall lemma on $a' = a H$, 
    \[
        a(\eta) = a_0 \exp{\int_{\eta_0}^\eta H(\tau) \d \tau}, 
    \]
    hence both $a$ and $a^{-1}$ are bounded in $I_+$. Since 
    \[
        \frac{\d H'}{\d \eta} = H'', \qquad \frac{\d H''}{\d \eta} = A(\eta) H' +  B(\eta),
    \]
    where $A(\eta)$ and $B(\eta)$ are some bounded functions on $I_+$, one can similarly show through Gr\"{o}nwall inequalities that both $H'$ and $H''$ are bounded as well. So, the solution $z(\eta)$ lies within a compact subset of $\mathcal U$. Thus, by the continuation criterion for ODEs it would then extended beyond $\eta_+$, hence contradicting maximality on $I_+$ (see \cite[Corollary~2.16]{Teschl2012ordinary}). Therefore, \Eq \eqref{eqn:sup-H} follows.
\end{proof}

\begin{remark}
    The previous result concerning global maximal solutions provides no information about their long-time behavior, since this maximality condition is compatible both with a completeness property of solutions, and with an exponential growth for large conformal times. In fact, the existence of exponentially growing solutions in time, commonly referred as ``runaway solutions", is a well-known issue in Semiclassical Gravity, arising already at the level of linear perturbations around Minkowski spacetime driven by massless quantum scalar fields, see, e.g., \cite{Horowitz1980,Flanagan1996,Suen1989}. The existence of such solutions, with characteristic growth times of the order of the Planck time, has called into question the validity of the semiclassical approximation near the Planck scale \cite{Anderson2003,Hu2004}. This has also motivated the introduction of reduction-of-order methods aimed at removing the higher-order derivative contributions that are source of those spurious modes \cite{Parker1993,Simon1990} (see \cite{Gao2023} for an application of those methods to the closed FLRW setting). In our case, we shall retain the full higher-order structure of the semiclassical equations, and we shall investigate  numerically the resulting dynamics even for $\gamma \neq 0$, leaving open the question about the stability of solutions at large times. In this respect, the renormalisation freedom $\gamma$ introduces a further characteristic length scale proportional to $\sqrt{G |\gamma|}$, as discussed in Sec.~\ref{sec:numerics}.
\end{remark}

The degenerated case $\gamma = 0$ and the rest case $a'_0 = 0$ shall be analysed in the following sections. In the former case, the dynamical equation \eqref{eqn:trace-eq-massless} is reduced to a second-order ODE in $a(\eta)$ that can be solved analytically from the initial data $(a_0,a'_0)$; in the latter case, the energy constraint collapses into a condition for the initial data $a''_0$.

\subsection{Inconsistency of Quantum Dust}
\label{subsec:qdust}

Before proceeding with the remaining cases, in this subsection we show that a semiclassical counterpart of the classical Oppenheimer-Snyder collapse for the interior of the star cannot be achieved in the massless, conformally coupled case, i.e., it cannot be modeled by a pressureless dust, for every choice of the free parameter $\gamma \in \mathbb{R}$ in \Eq \eqref{eqn:trace}. 

\begin{proposition}
    Under the assumptions of Proposition \ref{prop:RSET-reconstruction}, an Oppenheimer--Snyder interior satisfying 
    \be
        \expvalom{p}(\eta) = 0
    \ee
    for all $\eta \geq \eta_0$ is not solution of the semiclassical Einstein equations for every $\gamma \in \mathbb{R}$.  
\end{proposition}
\begin{proof}
    Let us assume that the renormalised quantum stress-energy tensor sourcing the semiclassical Einstein equations is 
\be
\label{eqn:OS-semicl}
    \expvalom{T_{\mu\nu}} = \expvalom{\varrho} u_\mu u_\nu,
\ee
and its trace would be completely defined in terms of the energy density $\expvalom{{T_{\rho}}^{\rho}} = -\expvalom{\varrho}$. Then, the dynamics sourced by \Eq \eqref{eqn:OS-semicl} is exactly the same as obtained in the classical case; see Section \ref{sec:classical-OS}. Using  
the classical equations
\be
    {a'}^2 + a^2 = \frac{8 \pi G C}{3} a, \qquad a'' + a = \frac{4 \pi G C}{3},
\ee
in the trace anomaly \eqref{eqn:trace-anomaly}, we obtain
\be
    \cA[g] = \frac{2 G^2 C^2}{135 a^6}.
\ee
Taking into account that $R = 8\pi G C/a^3$ on the classical Oppenheimer-Snyder solutions, \Eq \eqref{eqn:trace-eq-massless} reads
\be
    C a^3(\eta) + 24 \pi G \gamma C a(\eta) + G^2 C^2 \left( \frac{2}{135} - 96 \pi^2 \gamma \right) = 0.
\ee
Since $C \neq 0$ and $a(\eta)$ is continuous and non constant on $I_\eta = [\eta_0,\eta] \subset \mathbb{R}$, this equation does not admit solution on $I_\eta$ for all $\eta > \eta_0$.
\end{proof}

\subsection{The Lower-order Case $\gamma =0$}
\label{sub:freedom-zero}

If the free renormalisation freedom $\gamma$ is set to zero, the system \eqref{eqn:semiclassical-system} simplifies considerably, because the higher-order derivative terms vanish. So, the dynamical equation \eqref{eqn:trace-eq-massless} turns to be second-order ODE for $a(\eta)$ dictated only by the trace anomaly \eqref{eqn:trace-anomaly}
\be
\label{eqn:trace-eq-massless-gamma0}
    -\frac{6 (8 \pi G)^{-1}}{a^2} \left(\frac{a''}{a} + 1 \right)= \frac{1}{240\pi^2 a^8(\eta)} \left(a^2+ a'^2 \right) \left({a'}^2 - a a'' \right).
\ee
with initial data $(a_0,a_0')$; since only two initial conditions on the scale factor are needed, the dust-like condition given in \Eq \eqref{eqn:initial-zero-pressure} shall not be assumed in this section. On the one hand, the free initial radius $\cR_0$ given in \Eq \eqref{eqn:a0-initial-radius} fixes the value of $a_0$; on the other hand, $a'_0$ is provided by the energy constraint \eqref{eqn:energyconst-C}, which reduces to
\be
    \label{eqn:00-eta0-gamma0}
    3 \left( 1 + H_0^2 \right) = \frac{G}{120\pi a_0^2} \left( 1 + H_0^2 \right)^2.  
\ee
In addition, the initial mass $M_0$ defined in \Eq \eqref{eqn:initial-MS-energy} is now determined by $a_0$ and the Hubble parameter $H_0$ solving \Eq \eqref{eqn:00-eta0-gamma0}. Since $1 + H_0^2 > 0$, the energy constraint is equivalent to
\be
\label{eqn:sc-reduced-initial-constraint}
     H_0 = \pm \sqrt{\frac{a_0^2}{\ell^2} - 1},
\ee
and consequently
\be
\label{eqn:sc-admissibility}
    a_0 \geq \ell \qquad \Leftrightarrow \qquad \cR_0 \geq \ell \sin\chi_0.
\ee

Closed de-Sitter solutions of the semiclassical Einstein equations driven by the conformal trace anomaly is well-known in literature in cosmological setting, see, e.g., \cite{Starobinsky1980,Nojiri2000,Gao2023} (see also \cite{Melella2025} for a class of static solutions describing stellar interiors under the influence of quantum contributions). Similarly, the dynamics of trapping horizons have been also investigated in this framework \cite{Ellis2003,Faraoni2011,Harada2018}. In the following analysis, we firstly derive those solutions within the initial value formulation explained in Section \ref{subsec:semiclassical-EKG-system}, and then we characterise the evolution of the trapping horizons in the stellar interior in terms of the initial data. To this end, let us introduce the length scale
\be
\label{eqn:length-scale-gamma0}
    \ell \doteq \sqrt{\frac{G}{360\pi}}.
\ee

\begin{remark}
We should note that $\ell \simeq 0.03 \, \ell_P$, i.e., the length scale is sub-Planckian. Thus, the bounce that will be discussed lies at scales where the validity of the semiclassical approximation used is doubtful. 
\end{remark}

Then, the following two results hold, according to the choice of initially contracting or expanding data. In the former case, the star contract until a given value $\eta=\eta_b$ fixed by initial data, reaches a strictly positive minimum $\cR_{\mathrm b}$ then subsequently expands without recollapse, namely describing a bounce. In the latter case, the initially expanding data lead to continued expansion in the future of the initial hypersurface, and the bounce belongs to the past extension of the solution. Our analysis about the location of the trapping horizons agrees with the analysis of closed de Sitter spacetimes given in \cite{Harada2018}; in our case, we restrict the attention to the stellar region $\chi \in (0,\chi_0]$.

\begin{proposition}[Contracting initial data] 
\label{prop:sc-contracting}
Let $a_0>\ell$, 
\[
    H_0 = -\sqrt{\frac{a_0^2}{\ell^2}-1} < 0.
\]
and
\be
 \label{eqn:sc-contracting-bounce}
    \eta_{\mathrm b} \doteq \eta_0 - \arctan H_0 = \eta_0 + \arccos\left(\frac{\ell}{a_0}\right) \in \left[\eta_0, \eta_0 + \frac{\pi}{2}\right).
\ee
The trace semiclassical equation \eqref{eqn:trace-eq-massless-gamma0} has the unique maximal positive solution
\be
\label{eqn:sc-solution}
    a(\eta)=\frac{\ell}{\cos(\eta-\eta_{\mathrm b})}, \qquad H(\eta)=\tan(\eta-\eta_{\mathrm b})
\ee
in $\eta \in \left(\eta_{\mathrm b}-\frac{\pi}{2},\eta_{\mathrm b}+\frac{\pi}{2}\right)$. The Misner--Sharp mass reads
\be
\label{eqn:sc-boundary-mass}
    M(\eta) = \frac{a(\eta)\sin^3\chi_0}{2G} \left(1 + H(\eta)^2\right) = \frac{\cR (\eta)^3}{2G\ell^2},
\ee
with initial mass
\be
\label{eqn:sc-boundary-mass-0}
 M_0 = \frac{\cR_0^3}{2G\ell^2} = \frac{180\pi}{G^2}\cR_0^3.
\ee 

Finally, any marginal symmetry sphere in the interior has areal radius $\cR=\ell$. On the contracting branch it generates a null future
inner trapping horizon $\chi_{\mathrm{F}}(\eta)$, which meets the boundary at
\be
\label{eqn:sc-future-crossing}
    \eta_{\mathrm F} = \eta_{\mathrm b} - \frac{\pi}{2} + \chi_0
\ee
whenever $\eta_0\leq\eta_{\mathrm F}$. On the subsequent expanding branch a null past inner trapping horizon $\chi_{\mathrm{P}}(\eta)$ enters the interior through the boundary at
\be
 \label{eqn:sc-past-crossing}
    \eta_{\mathrm P} = \eta_{\mathrm b}+\frac{\pi}{2}-\chi_0.
\ee
In the maximal solution for $\eta \geq \eta_0$ the portions of the horizons within the stellar patch have respective time ranges $\eta \in [\eta_0, \eta_{\mathrm F}]$ and $\eta \in [\eta_{\mathrm P},\eta_{\mathrm b}+\frac{\pi}{2})$.
\end{proposition}

\begin{proof}
Since 
\be
    \frac{a''}{a} = H' + H^2, \qquad a^2 + {a'}^2 = a^2 \left(1 + H^2\right), \qquad {a'}^2 - a a'' = -a^2 H',
\ee
and recalling the definition of $\ell$ given in \Eq \eqref{eqn:length-scale-gamma0}, the trace equation can be written as
\be
    a^2 \left(1+ H^2 + H' \right) = 2 \ell^2 \left(1 + H^2\right) H'.
\ee
Similarly, the energy constraint can be written as
\be 
    a_0^2 = \ell^2 (1 + H_0^2).
\ee
As it is conserved along the whole evolution $\eta \geq \eta_0$, the following constraint holds
\be
\label{eqn:sc-preserved-constraint}
    a^2 = \ell^2 (1 + H^2).
\ee
Hence, the above trace equation simplifies as
\be
    H' = 1 + H^2,
\ee
which can be integrated in $[\eta_0, \eta]$ to obtain $H(\eta) = \tan (\eta - \eta_{\mathrm b})$ along the principal branch $\arctan\mathcal H_0\in(-\pi/2,\pi/2)$ . Finally, solving $a' = a H(\eta)$ for $\eta \in \left(\eta_{\mathrm b}-\frac{\pi}{2},\eta_{\mathrm b}+\frac{\pi}{2}\right)$, such that $\cos (\eta_0 - \eta_b) > 0$, provides
\be
    a(\eta) = \frac{a_0 \cos (\eta_0 - \eta_{\mathrm b})}{\cos (\eta - \eta_{\mathrm b})}.
\ee
Thus, \Eq \eqref{eqn:sc-solution} follows after using the energy constraint to write
\be
    \cos (\eta_0 - \eta_b) = \cos (\arctan H_0) = \frac{1}{\sqrt{1 + H_0^2}} = \frac{\ell}{a_0}. 
\ee
Since $H_0<0$, $\eta_0<\eta_{\mathrm b}$, and there exists a minimum at $\eta=\eta_{\mathrm b}$, where $a(\eta_{\mathrm b}) = \ell$, $a'(\eta_{\mathrm b})=0$, and $a''(\eta_{\mathrm b})=\ell > 0$. Eventually, \Eqs \eqref{eqn:sc-boundary-mass} and \eqref{eqn:sc-boundary-mass-0} follow after using \Eq \eqref{eqn:sc-preserved-constraint} into the definition \eqref{eqn:Misner-Sharp} of Misner--Sharp energy.

To analyze the horizons, we evaluate \Eqs \eqref{eqn:theta-product}, \eqref{eqn:marginal-surf}, which read
\be
    \theta_+\theta_- = 4\left(\frac{1}{\ell^2}-\frac{1}{\cR^2}\right), \qquad h^{AB}\partial_A \cR \partial_B \cR = 1-\frac{\cR^2}{\ell^2}.
\ee
The trapped surfaces are therefore located in the stellar patch at $\mathcal R(\eta) > \ell$, while the marginal ones at $\cR(\eta) = \ell$. During the contraction $\eta < \eta_{\mathrm b}$
\be
    \theta_+ \eqH 0 \qquad \Leftrightarrow \qquad H(\eta) = \tan(\eta - \eta_b) = - \cot \chi = \tan \left( \chi - \frac{\pi}{2} \right),
\ee
see \Eq \eqref{eq:squared-horizon-condition}, i.e, 
\be
    \chi_{\mathrm F} = \frac{\pi}{2} + \eta - \eta_{\mathrm b}.
\ee
determines the location of the horizon $\gH_{\mathrm F}$ of fixed radius $\ell$ at time $\eta$. Since
\be
    \theta_- \eqH - \frac{4}{a} \cot \chi < 0, \qquad 
    \cL_{\ell_-} \theta_+ \eqH  \frac{4}{a^2 \sin^2 \chi} = \frac{4}{\ell^2} > 0, 
\ee
and
\be
    \frac{\d \chi_\mathrm{F}}{\d \eta} = 1, \qquad \d s^2 \lvert_{\Omega = 0} \eqH a^2 \left( - 1 + \left( \frac{\d \chi_{\mathrm F}}{\d \eta}\right)^2 \right) \d \eta^2 = 0,
\ee
$\gH_{\mathrm F}$ is a null future inner trapping horizon. On the contrary, during the expansion $\eta > \eta_{\mathrm b}$, 
\be
    \theta_- \eqH 0 \qquad \Leftrightarrow \qquad \tan(\eta - \eta_b) = \cot \chi = \tan \left(\frac{\pi}{2} - \chi \right).
\ee
Since
\be
    \theta_+ \eqH \frac{4}{a} \cot \chi > 0, \qquad \cL_{\ell_+} \theta_- \eqH  \frac{4}{a^2 \sin^2 \chi} = \frac{4}{\ell^2} > 0,
\ee
and
\be
    \frac{\d \chi_\mathrm{P}}{\d \eta} = -1, \qquad \d s^2 \lvert_{\Omega = 0} \eqH a^2 \left( - 1 + \left( \frac{\d \chi_{\mathrm P}}{\d \eta}\right)^2 \right) \d \eta^2 = 0,
\ee
the horizon $\gH_{\mathrm P}$ defined by 
\be
    \chi_{\mathrm P}(\eta)= \frac{\pi}{2} - \eta + \eta_{\mathrm b}
\ee
is a null past inner trapped horizon. In both cases, the central region $0< \cR <\ell$ is untrapped, and the intersection with the stellar boundary dictated by $H^2(\eta) = \cot^2(\chi_0)$ are given by \Eqs \eqref{eqn:sc-future-crossing}, \eqref{eqn:sc-past-crossing}.

\end{proof}

The evolution of the future inner trapping horizon $\gH_\mathrm{F}$, with $\cR_\mathrm{F} = \ell$, proceeds as follows. During the contraction $\eta < \eta_\mathrm{b}$, taking into account that $\cot{\chi} > 0$ for all $0 < \chi \leq \chi_0 < \pi/2$ and $H(\eta) < 0$, $\theta_+ = 2 (H + \cot{\chi})/a$ decrease as $\chi$ increases, and thus the spheres with $\chi < \chi_{\mathrm F}$ are untrapped ($\theta_+ > 0)$; on the contrary, for $\chi > \chi_{\mathrm F}$ they are future trapped ($\theta_+ < 0)$. So, there exists an outer layer $\chi_\mathrm{F} < \chi < \chi_0$ that is trapped. Notice instead that $\theta_- = 2 (H - \cot{\chi})/a$ is always negative for all $0 < \chi \leq \chi_0 < \pi/2$. 

Therefore, if $\cR _0 > \ell$, with $\eta_0<\eta_{\mathrm F}$, then the future inner trapping horizon, together with the outer layer, lay inside the stellar interior. When the contraction starts, $\chi_{\mathrm F}(\eta)$ increases ($\chi'_\mathrm{F}(\eta) > 0$), the trapped layer shrinks, and the marginal surface exits through the boundary at $\eta_{\mathrm F}$ given in \Eq \eqref{eqn:sc-future-crossing}. On the contrary, if $\mathcal R_0 < \ell$, then $\eta_{\mathrm F} < \eta_0$, and thus the marginal surface lays in the past of the evolution. So, no marginal sphere either initially or during the remaining contraction is manifest. In the limit case $\mathcal R_0 = \ell$, $\eta_0 = \eta_{\mathrm F}$, and then the stellar surface coincides with the future inner trapping horizon; immediately after, it becomes untrapped just as the interior. In all these cases, the contracting evolution ends in the bounce, which happens at $\eta = \eta_\mathrm{b}$ when $a = \ell$ and $\cR_\mathrm{b} = \ell \sin \chi_0 < \cR_0$, and then the star expands. 

During the expansion $H > 0$, $\theta_+ > 0$ for all $0 < \chi \leq \chi_0 < \pi/2$. The surface $\chi_\mathrm{P}(\eta)$ identifying the past inner trapping horizon $\gH_\mathrm{P}$ decreases ($\chi'_\mathrm{P}(\eta) < 0$), while the radius of the boundary of the star $\cR_\Sigma(\eta)$ increases, reaching $\ell$ at $\eta = \eta_{\mathrm P}$ given in \Eq \eqref{eqn:sc-past-crossing}, when $\gH_\mathrm{P}$ enters the interior. Hence, the star continues to expand and the outer layer $\chi_{\mathrm P} < \chi \leq \chi_0$ is past trapped ($\theta_\pm > 0$).

\begin{proposition}[Expanding initial data]
\label{prop:sc-expanding}
Let $a_0>\ell$ and
\[
 H_0 = +\sqrt{\frac{a_0^2}{\ell^2}-1} > 0.
\]
The unique maximal positive solution is still given in \Eq \eqref{eqn:sc-solution}, with 
\be
\label{eqn:sc-expanding-bounce}
    \eta_{\mathrm b} = \eta_0 - \arctan H_0 = \eta_0 - \arccos\left(\frac{\ell}{a_0}\right) < \eta_0.
\ee
Here, $\eta_{\mathrm b}$ locates the bounce in the past extension of the solution. For every $\eta_0 \leq \eta < \eta_{\mathrm b}+\pi/2$ the stellar boundary expands strictly without bounce or recollapse. There are no future trapped marginal surface for $\eta \geq \eta_0$, because any marginal sphere belongs to the null past inner horizon, which crosses the boundary at $\eta_{\mathrm P}$ defined as in \Eq \eqref{eqn:sc-past-crossing} with $\eta_{\mathrm b}$ given in \Eq \eqref{eqn:sc-expanding-bounce}.
\end{proposition}

\begin{proof}
The proof proceeds as in the previous Proposition, because the arguments to achieve the solution do not depend on the sign of $H_0$; in particular, 
for $H_0 > 0$, integration of the same reduced system gives \eqref{eqn:sc-expanding-bounce}, with $0< \eta -\eta_{\mathrm b} < \frac{\pi}{2}$. 

Recalling that $0 < \chi \leq \chi_0 < \pi/2$, in this case the expansion $\theta_+ = 2(\mathcal H+\cot\chi)/a > 0$, and hence no surface can be future trapped. On the other hand, the condition $\theta_-=0$ still identifies the null and past inner horizon $\gH_\mathrm{P}$ as before. 
\end{proof}

Since the bounce is located in the past of the initial data, the evolution of the past inner horizon proceeds similarly as in the expansion case describe before. In particular, the boundary of the star crosses $\gH_\mathrm{P}$ when $\mathcal R_\Sigma=\ell$, i.e., at $\eta = \eta_\mathrm{P}$; then, $\mathcal R_\Sigma$ increases strictly to infinity along the maximal expanding branch. If $\mathcal R_0>\ell$, then the crossing has already occurred in the past ($\eta_{\mathrm P} < \eta_0$), so both a past inner horizon and an anti-trapped outer layer are present initially; then this layer grows as the boundary expands. If $\mathcal R_0=\ell$, then the boundary is already marginal at $\eta_0=\eta_{\mathrm P}$, and the past horizon lies strictly inside for $\eta > \eta_0$. Finally, if $\mathcal R_0<\ell$, all initial spherical surfaces are untrapped, and the stellar boundary becomes past trapped at $\eta = \eta_{\mathrm P}$; hence, $\gH_\mathrm{P}$ and the past trapped outer layer lie inside the interior.

\begin{remark}
\label{rem:dS}
Both propositions describe portions of the same closed de Sitter geometry in FLRW coordinates. If we parametrise the solution given in \Eq \eqref{eqn:sc-solution} in the proper time $d\tau=a\,d\eta$, and we denote $x = (\tau - \tau_\mathrm{b})/\ell \in \mathbb{R}$, $y = \eta - \eta_\mathrm{b}$, $|y| < \pi/2$, then
\be
x = \int_{0}^y \frac{\d u}{\cos u} = \log(\sec y + \tan y),
\ee
namely $\e^x = \sec y + \tan y$, and similarly $\e^{-x} = \sec y - \tan y$; thus, $\sec y = \cosh x$, which means that
\be
\label{eqn:sc-proper-time}
    a(\tau)=\ell\cosh\left(\frac{\tau-\tau_{\mathrm b}}{\ell}\right).
\ee
So, the line element
\be
\d s^2_{\mathrm{dS}} = -\d \tau^2 + \ell^2 \cosh^2\left(\frac{\tau-\tau_{\mathrm b}}{\ell}\right) \left(\d\chi^2 + \sin^2\chi\,\d\Omega_2^2 \right)
\ee
defined by \Eq \eqref{eqn:sc-proper-time} describes a closed de Sitter spacetime in global coordinates $(\tau,\chi,\theta,\varphi)$, $0 \leq \chi \leq \chi_0$, with curvature radius $\ell$. Using $G_{\mu\nu} = (-3/\ell^2) g_{\mu\nu}$ in the semiclassical Einstein equations, it follows that the semiclassical source selected by these equations satisfies
\be
\label{eqn:sc-equation-of-state}
    \expvalom{\varrho}^\mathrm{dS} = \frac{3}{8\pi G\ell^2}>0, \qquad \expvalom{p}^\mathrm{dS} = - \expvalom{\varrho}^\mathrm{dS}.
\ee
\end{remark}

\subsection{The Rest Case $a'_0 = 0$}
\label{sub:rest-case}

The second special case of the system \eqref{eqn:semiclassical-system} is provided by the rest initial condition $a'_0 = 0$ for the collapsing star, as the initial data $a_0''$ and $a_0^{(3)}$ partially change from the generic case. Firstly, $a_0'=0$ uniquely fixes the value of the initial mass of the star in terms of the initial radius, namely
\be
\label{eqn:staticMG}
    M_0 = \frac{\cR_0 \sin^2 \chi_0}{2 G}.
\ee
Similarly, it makes $a''_0$ completely determined by the initial radius through the dust-like condition of zero pressure given in \Eq \eqref{eqn:a0second-zero-pressure}, which reads 
\be
\label{eqn:initial-dat-spec-2}
    a''_0 = - \frac{a_0}{2} = -\frac{\cR_0}{2 \sin \chi_0}. 
\ee
Hence, the energy constraint \eqref{eqn:energyconst-C} reduces to 
\be
\label{eqn:initial-dat-spec-1}
    a_0^2 = \frac{G}{360\pi} + 6 \pi G \gamma, 
\ee
So, in the rest case there exists a compatibility condition between $a_0$ and $\gamma \neq 0$, which fulfills   
\be
    \gamma = \frac{a_0^2}{6\pi G} - \frac{1}{2160\pi^2} = \frac{\cR_0^2}{6\pi G \sin^2\chi_0} - \frac{1}{2160\pi^2}.
\ee
Actually, \Eq \eqref{eqn:initial-dat-spec-1} is well-defined for 
\be
\label{eq:rest-gamma-bound}
    \gamma > - \frac{1}{2160\pi^2}.
\ee
Finally, $a^{(3)}_0 \in \mathbb{R}$ is a free parameter for the system. Based on this, the dynamical equation \eqref{eqn:trace-eq-massless} is a fourth-order ODE in $a(\eta)$, and it can be written in terms of $H(\eta)$ as a system of ODEs in normal form
\be
\label{eqn:trace-eq-massless-gamma0-rest}
    \begin{cases}
        \displaystyle H'''= \left(2 + 6 H^2 - \frac{1 + H^2}{1440 \pi^2 \gamma} \right)H' + \frac{a^2}{8\pi G \gamma} \left( 1 + H^2 + H' \right), \\
        \displaystyle a' = a H.
    \end{cases} 
\ee
Therefore, in a similar way as in the general case, it admits a unique maximal solution when endowed with initial data
\be
\label{eqn:staticsystem}
    \left( H_0=0, H_0' = -\frac{1}{2}, H_0'' = \frac{a_0^{(3)}}{a_0} \in \mathbb{R} \right), \qquad a_0 = \frac{\cR_0}{\sin \chi_0} > 0.
\ee
However, an explicit global analytic solution cannot be easily achieved; so, we shall perform numerical analysis in the next section to study the behavior of its solutions.

\section{Numerical Analysis}
\label{sec:numerics}

In this section we will present the numerical results of our model. We explore the parameter space to examine for which values of the parameters we have collapse or not. In the general case, we have four independent parameters: $\cR_0$, $M_0$, $\chi_0$, and $\gamma$. Let us recall that in the stellar patch  described by the metric \eqref{eqn:RW-metric} both $a$ and $\cR$ have dimensions of length. To keep trace of the different regimes where quantum effects may be relevant in the collapse, let us define the dimensionless parameter
\be
    \epsilon = \frac{G}{(2GM_0)^2} = \frac{\ell_P^2}{(2GM_0)^2} = \left( \frac{m_\mathrm{P}}{2M_0} \right)^2
\ee
in terms of the Planck length $\ell_P = \sqrt{G}$ and the Planck mass $m_\mathrm{P} = \sqrt{G^{-1}}$, in units $c = \hbar =1$. Whenever $\epsilon \ll 1$, the mass of the star $M_0$ is far from the Planckian regime, i.e., $2GM_0 \gg \ell_P$. Notice that, working in units $2GM_0 =1$, i.e., $2GM_0 = \cO(1)$, then $\epsilon = G \ll 1$. Specifically, we shall explore the regime $|\gamma| = \cO(\epsilon^{-1}) \gg 1$ assuming that $a_0 = \cO(1)$ just as $2GM_0$, and hence
\be
\label{eq:gamma-scaling}
    \frac{G \gamma}{a_0^2} = \cO(1), \qquad \frac{G}{a_0^2} \ll 1.
\ee
In this way, the non-classical contributions, e.g., in \Eq \eqref{eqn:00-eta0} become relevant during the collapse. 

To make evident the scale of the renormalisation freedom $\gamma$, we may follow the
standard convention for the scalar field mass in Starobinsky models of inflation, in
which the Einstein--Hilbert Lagrangian contains $R^2$ (see, e.g., \cite{Ketov2012,Ketov2022}), and introduce a mass scale $m_\gamma$ through
\be
  |\gamma| \doteq \frac{m_P^2}{m_\gamma^2},
  \label{eq:gamma-scale}
\ee
where $\gamma<0$ corresponds to the non-tachyonic sign of the Starobinsky convention. The regime $|\gamma|\gg 1$ corresponds to $m_\gamma \ll m_P$, and the associated length scale
\be
  \lambda_\gamma \doteq \frac{1}{m_\gamma} = \frac{\sqrt{|\gamma|}}{m_P} = \sqrt{G|\gamma|} = \mathcal{O}(1)
  \label{eq:lambda-gamma}
\ee
is of the same order as $a_0$ and $2GM_0$. Since in this regime the $\gamma$-dependent
terms relevant for the dynamics enter through the combination $G\gamma$ (cf. \Eq \eqref{eq:gamma-scaling}), in the numerical analysis we use $\lambda_\gamma^2 = G|\gamma|$ as the control parameter. Moreover, we take $\gamma>0$ throughout, as required in the rest case by \Eq \eqref{eq:rest-gamma-bound} (in this notation, $\lambda_\gamma$ should be understood simply as the length scale $\sqrt{G|\gamma|}$).

For the numerical analysis, we shall finally fix $2GM_0 = 1$ so normalizing the initial gravitational radius to unity. As in the classical case we further parametrize the initial conditions in terms of the parameter
\be
    d \doteq \frac{\cR_0 \sin^2{\chi_0}}{2 G M_0} = \frac{1}{1 + H_0^2} \in (0,1] \,.
\ee
Moreover, if we require that the untrapped condition $2G M_0 < \cR_0$ holds, i.e., $H_0^2 < \cot^2\chi_0$, we can assume 
\be
    \sin^2 \chi_0 < d \leq 1.
\ee
Using $d$ and recalling $a_0 = \cR_0/\sin\chi_0$, the initial data given in \Eqs \eqref{eqn:initial-data-0}, \eqref{eqn:initial-data-00}, \eqref{eqn:initial-data-000} may be written as
\blea
    a_0' &=& \pm \frac{\cR_0}{\sin{\chi_0}}\sqrt{\frac{1-d}{d}} \label{eqn:initial-data-0-d} \,\\
    a_0'' &=& \frac{\cR_0}{\sin{\chi_0}} \frac{1-2d}{2d}  \label{eqn:initial-data-00-d} \,\\
    a_0''' &=& f(\cR_0,\chi_0,d,\gamma) \label{eqn:initial-data-000-d} \,.
\elea

\subsection{The Lower-order Case $\gamma =0$}

\begin{figure}
\begin{subfigure}{0.45\textwidth}
\centering
\includegraphics[height=4.5cm]{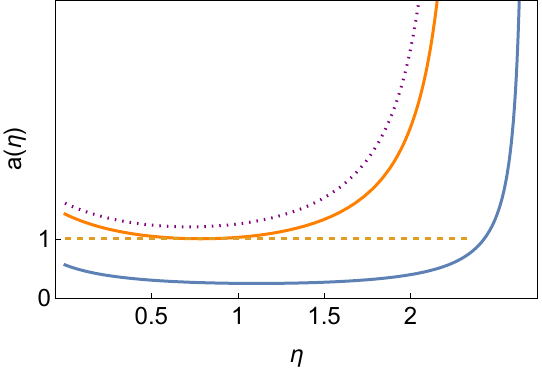}
\caption{Plot of the scale factor for $a_0'<0$, $\ell=1/4$ (blue), $\ell=1$ (orange) and $\ell=1.2$ (purple). All plots show a bounce which is of Planck scale but only the cases where $\ell<1$ show the star reaching below $a(\eta)=1$.}
\end{subfigure}
\begin{subfigure}{0.45\textwidth}
\centering
\includegraphics[height=4.5cm]{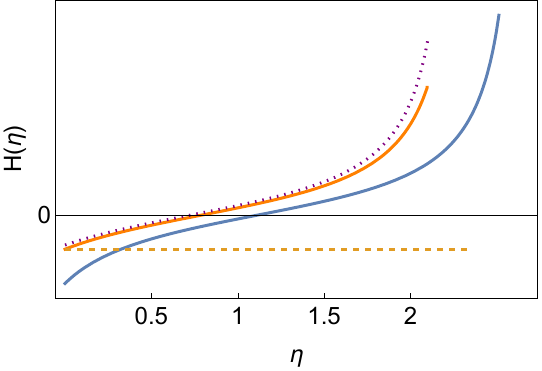}
\caption{Plot of the Hubble parameter for $a_0'<0$, $\ell=1/4$ (blue), $\ell=1$ (orange) and $\ell=1.2$ (purple). Only the cases where $\ell<1$ show the star crossing the trapped surface (dashed orange) before the bounce.}
\end{subfigure}
\caption{Plots for the evolution of the $\gamma=0$ case.}
\label{fig:gzerosing}
\end{figure}

In this special case, Eq.~\eqref{eqn:trace-eq-massless} simplifies significantly as only the trace anomaly term contributes. In addition the initial data simplifies as explained in Sec.~\ref{sub:freedom-zero}. We briefly mention this case here.

As explained in Sec.~\ref{sub:freedom-zero} this case is constrained by the length $\ell$. This allows only two more free parameters among $M$, $\mathcal{R}_0$, $d$ and $\chi_0$. Thus we cannot set $2GM=1$ and select both $\mathcal{R}_0$ and $d$ as we will do in the more general cases. Furthermore, the Planck scale bounce will not show numerically in the case we keep $\ell$ in natural units. Thus here we set $\ell=\mathcal{O}(1)$ in order to make the bounce visible as then $G=360\pi \ell^2$. Now we can fix either the mass or the initial radius of the star. To make the comparison easier we will select $2GM_0=1$.

That forces $\mathcal{R}_0=\ell^{2/3}$ and allows $d$ to be a free parameter. As before, with this selection $0 < d \leq \min(1, \ell^{2/3})$. The choice of $d$ does not change the dynamics so we set it to $d=\ell^{2/3}/2$. What changes the dynamics with this parameterization is the choice of $\ell$. Specifically, the star starts trapped for $\ell<1$, untrapped for $\ell>1$, while $\ell=1$ is the marginal case. The plots for $a_0'<0$ are shown in Fig.~\ref{fig:gzerosing}.

 \subsection{The Rest Case $a'_0 = 0$}

\begin{figure}
\begin{subfigure}{0.45\textwidth}
\centering
\includegraphics[height=4.5cm]{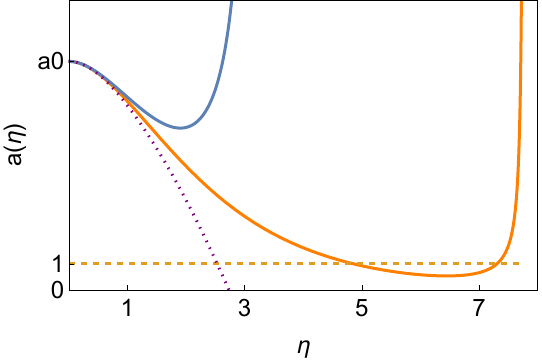}
\caption{Plot of the different evolution of the scale factor $a(\eta)$ depending on the value of the initial condition $a_0'''$. The dashed orange line is corresponding to $2GM_0$.}
\end{subfigure}
\begin{subfigure}{0.45\textwidth}
\centering
\includegraphics[height=4.5cm]{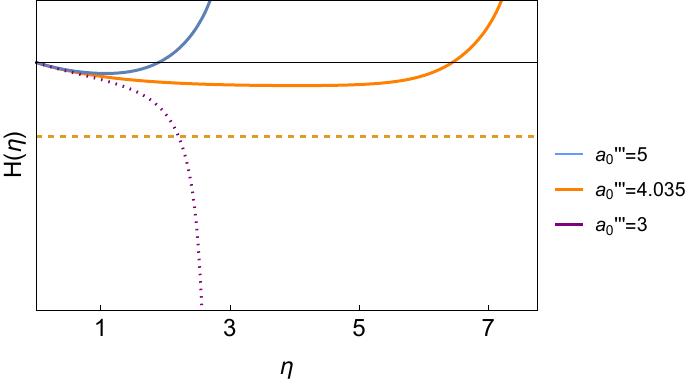}
\caption{Plot of the evolution of the Hubble parameter depending on the value of the initial condition $a_0'''$. The dashed orange line is the apparent horizon.}
\end{subfigure}
\caption{Plots for the evolution for the rest case for $\lambda_\gamma^2=4$. The purple dotted line is for $a_0'''=3$ and we have collapse and singularity formation. The blue line is for $a_0'''=5$ and the star never collapses. Finally the orange line is for $a_0'''=4.035$ and it does not collapse but it is a marginal case. The most interesting case is the marginal one (orange): while $a(\eta)$ crosses the $2GM_0$ line it never collapses. However, it never crosses the apparent horizon.}
\label{fig:statsing}
\end{figure}

\begin{figure}
    \includegraphics[width=7cm]{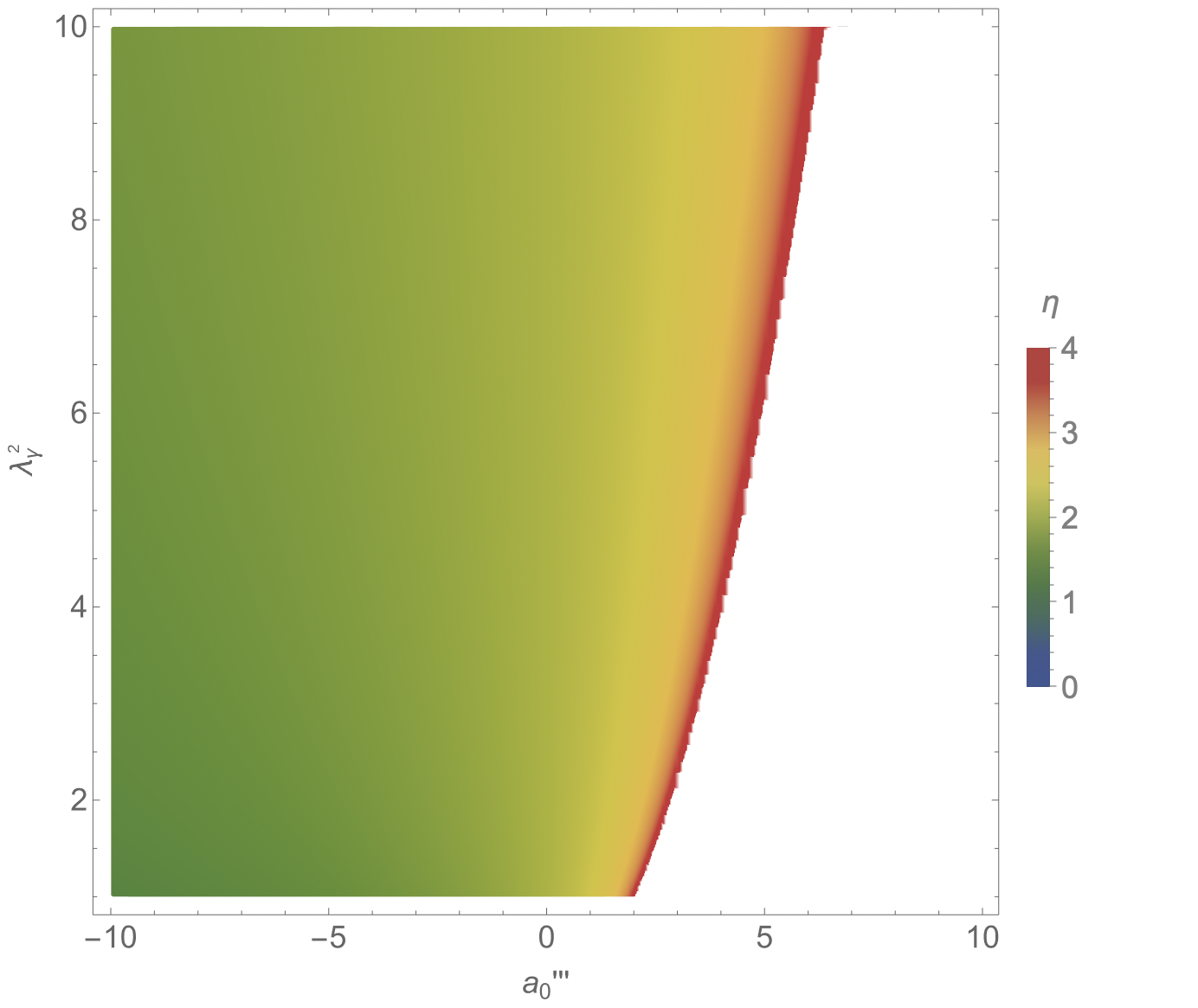}
\caption{Plot of the singularity time for different values of $a_0'''$ and $\lambda_\gamma$. The white region is where we don't have singular solutions.}
\label{fig:statsingpar}
\end{figure}

As mentioned in Sec.~\ref{sub:rest-case} in this case $a_0$, $a_0'$ and $a_0''$ are fixed. We only have to solve a system with the initial conditions of Eq.~\eqref{eqn:staticsystem}. As described, in this case the free parameters of the system are $a'''_0$ and $\lambda_\gamma$. As explained, to notice the effects of the renormalization freedom we will assume $\lambda_\gamma^2 \in[1,10]$. Dependent of these parameters, we have collapse or not.

In Fig.~\ref{fig:statsing} the different cases are shown. The star can either bounce or terminate in a singularity. However, there is a marginal case where the surface of the star crosses the $2GM_0$ line and then it expands again. When plotting the evolution of the Hubble parameter with the apparent horizon (Fig.~\ref{fig:statsing} (b)) according to Eq.~\eqref{eqn:conditionH} we see that the only case where the apparent horizon is crossed is when the collapse terminates in a singularity.

The dependence on the two parameters can be shown in Fig.~\ref{fig:statsingpar}. For larger $a_0'''$ the easier is to have singularity avoidance. The dependence on the parameter $\lambda_\gamma$ is perhaps more interesting: it seems that for larger $\gamma$ it is easier to have singular behavior of the solutions. 

\subsection{The General Case}

In this case we in principle have all parameters free, $\lambda_\gamma$, $d$, $\mathcal{R}_0$ as well as the sign of $a_0'$. The value of $\mathcal{R}_0$ is providing only a rescaling and does not change the qualitative behavior of the collapse. So we fix it for all plots to $\mathcal{R}_0=2$. 

\begin{figure}
\begin{subfigure}[t]{0.4\textwidth}
\centering
\includegraphics[width=5.7cm]{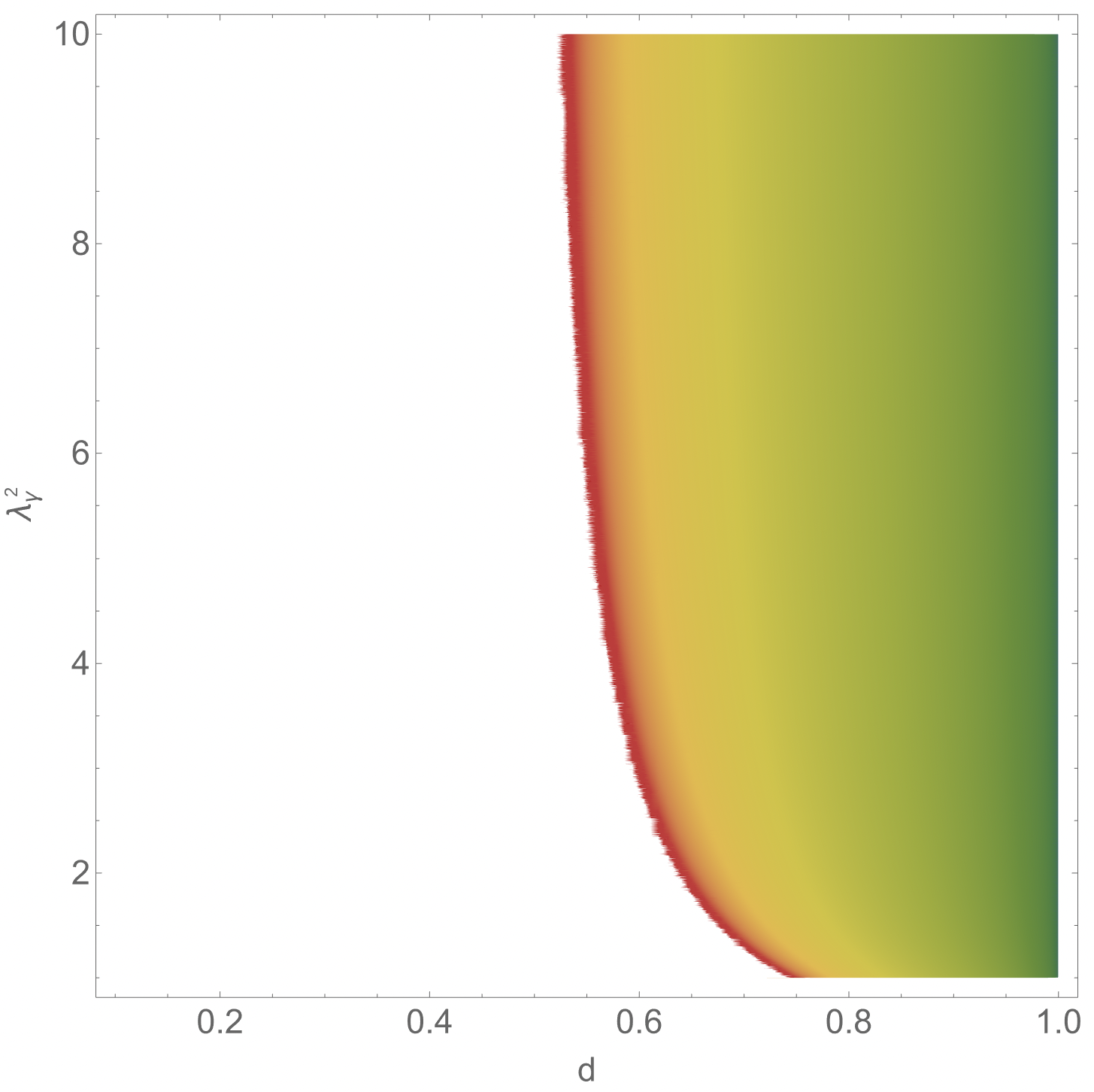}
\caption{Plot of the singularity time for different values of $\lambda_\gamma$ and $d$, for $a_0'>0$. The white area is where we do not observe collapse.}
\label{fig:singgenb}
\end{subfigure}
\begin{subfigure}[t]{0.4\textwidth}
\centering
\includegraphics[width=6.5cm]{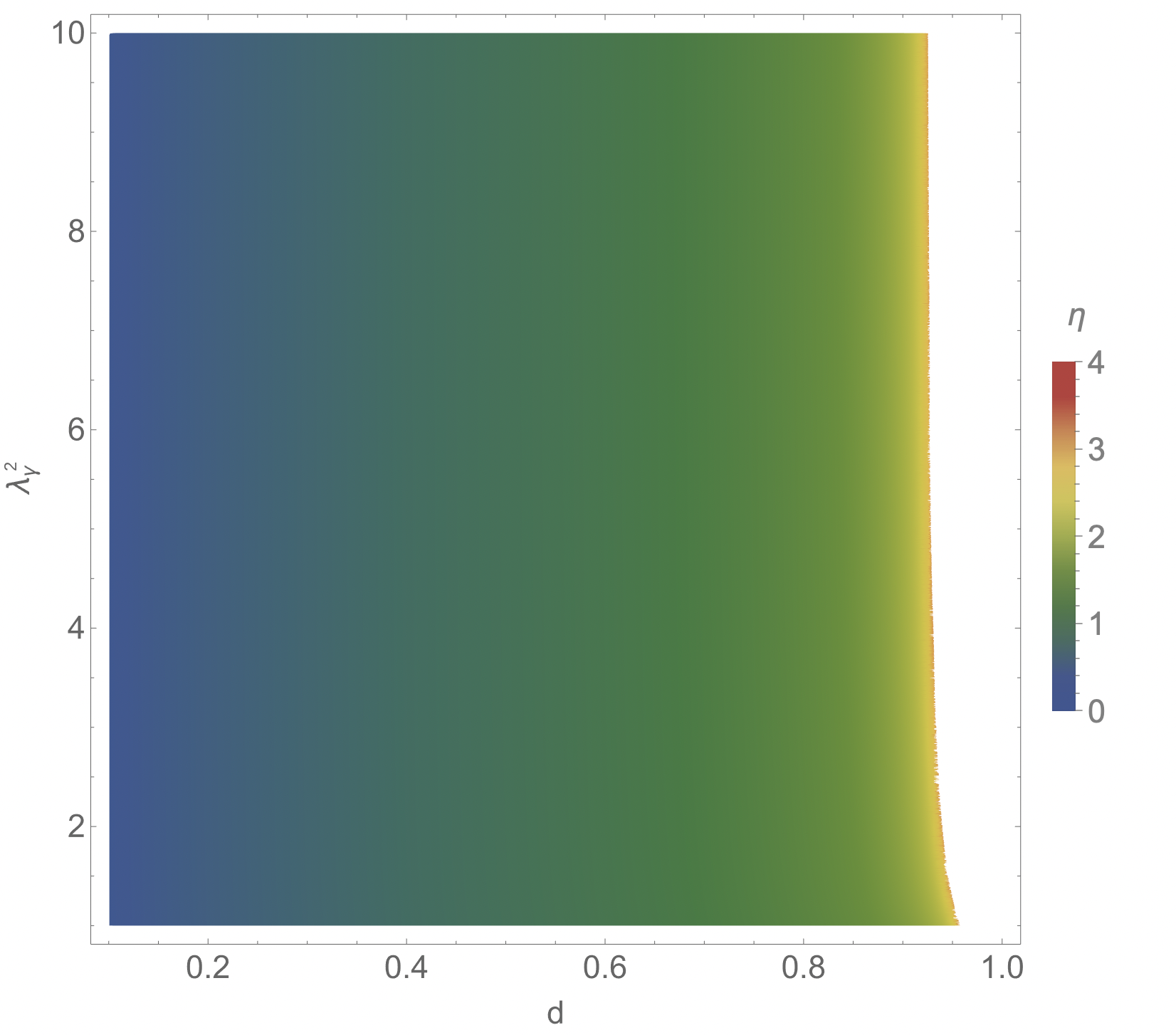}
\caption{Plot of the singularity time for different values of $\lambda_\gamma$ and $d$, for $a_0'<0$. The white area is where we do not observe collapse.}
\label{fig:singgena}
\end{subfigure}
\caption{Plot of the singularity time in the general case.}
\end{figure}

For $a_0'<0$ most solutions have a singularity, except those for larger values of $d$ (see Fig.~\ref{fig:singgena}). For $a_0'>0$ there is a more interesting behavior. For some values of $\lambda_\gamma$ and $d$ we do not have a collapse. Particularly interesting is the observation that for smaller values of $\lambda_\gamma$ the collapse is avoided. These results are summarized in Fig.~\ref{fig:singgenb}.

\begin{figure}
\begin{subfigure}{0.45\textwidth}
\centering
\includegraphics[height=4.5cm]{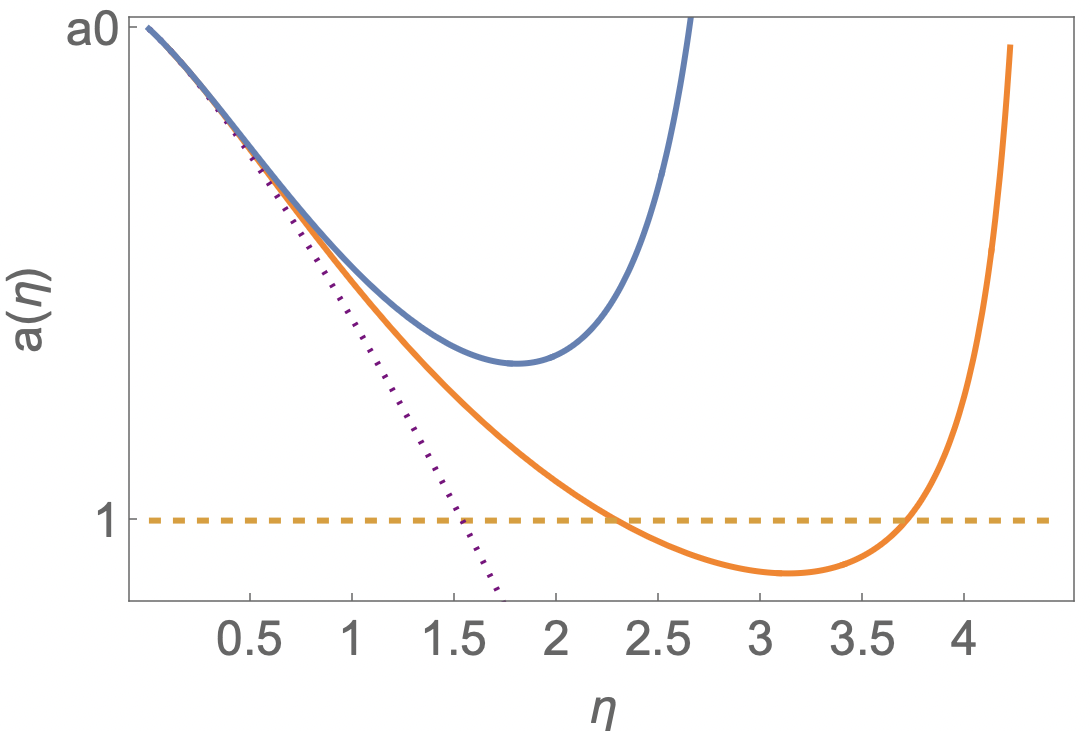}
\caption{Plot of the different evolution of the scale factor $a(\eta)$ depending on the value of $\lambda_\gamma$. The dashed orange line is corresponding to $2GM_0$. }
\end{subfigure}
\begin{subfigure}{0.45\textwidth}
\centering
\includegraphics[height=4.5cm]{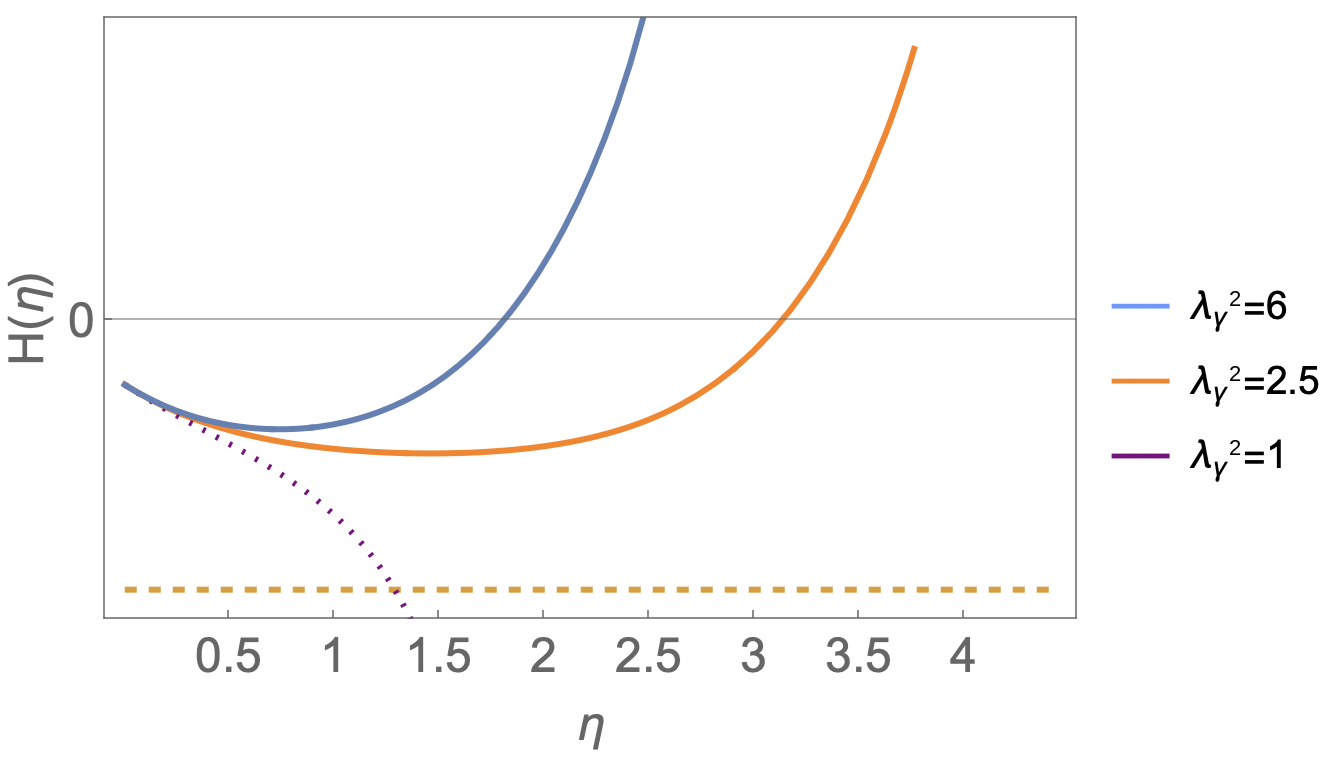}
\caption{Plot of the evolution of the Hubble parameter depending on the value of $\lambda_\gamma$. The dashed orange line is the apparent horizon.}
\end{subfigure}
\caption{Plots for the evolution for the general case for $d=0.94$ and $a_0'<0$. The purple dotted line is for $\lambda_\gamma^2=1$ and we have collapse and singularity formation. The blue line is for $\lambda_\gamma^2=6$ and the star never collapses. Finally the orange line is for $\lambda_\gamma^2=2.5$ and it does not collapse but it is a marginal case. The most interesting case is the marginal one (orange): while $a(\eta)$ crosses the $2GM_0$ line it never collapses. However, as in the rest case, it never crosses the apparent horizon.}
\label{fig:gensing}
\end{figure}

The behavior of the scale factor is shown in Fig.~\ref{fig:gensing}. The initially collapsing case ($a_0'<0$) is more interesting. We still have all cases, where the star collapses, bounces and the marginal case. Like the rest case though, if the surface crosses the apparent horizon, it ends up to a singularity. 

\section{Energy conditions}
\label{sec:energyconditions}

It is worth checking the energy conditions for our model, especially due to the appearance of solutions that do not terminate in a singularity. Penrose's singularity theorem \cite{Penrose:1964wq} uses the null energy condition (NEC) which states that
\be
    T_{\mu \nu}\ell^\mu \ell^\nu \geq 0 \,,
\ee
where $\ell^\mu$ is a null vector field. Penrose's theorem states that if the NEC is obeyed everywhere (along with the Einstein equations), and there exists a trapped surface, along with mild spacetime causality assumptions, a singularity is predicted. Here the singularity is defined as geodesic incompleteness (see also \cite{Fewster2010})\footnote{We should note that the original Penrose singularity theorem has a non-compact Cauchy hypersurface in its assumptions. This is not true in an FLRW universe but it could be obeyed in the exterior spacetime.}. 

We should note that in our solutions we did not observe crossing of the apparent horizon before the bounce, except in the case of the Planck scale bounces that were discussed in Sec.~\ref{sub:freedom-zero}. However, we expect the refocusing of the null geodesics, especially in the case of initial contraction to be accompanied by violation of the NEC. About the relation between the bounce and the violation of the strong energy condition (SEC), see \cite{Molina-Paris1998}.

\subsection{The Lower-order Case $\gamma =0$}

In closed FLRW spacetimes, the null energy condition (NEC) can be formulated by recalling the form of the (quantum) stress-energy tensor as perfect fluid \eqref{eqn:perfect-fluid}. For every null vectors $\ell^\mu$ it holds that
\be
\label{eqn:NEC}
    T_{\mu\nu} \ell^\mu \ell^\nu =  (\varrho + p ) (u \cdot \ell)^2 \geq 0 \qquad\Leftrightarrow\qquad \varrho + p \geq 0     
\ee
Using the (semi)classical Einstein equations, it can be also written as
\be
    p + \varrho = \frac{2}{8 \pi G a^2} \left(1 + H^2 - H' \right) \geq 0 \qquad\Leftrightarrow\qquad H' \leq 1 + H^2,
\ee
where $H(\eta)$ is a solution of the (semi)classical Einstein equations. In this subsection we shall analyse a semiclassical closed FLRW in the lower-order case $\gamma =0$, and we shall give an analytical proof of both the violation of NEC \eqref{eqn:NEC} and of its average version, namely the averaged null energy condition (ANEC) (the case $\gamma = 0$ in the saturated case $p + \varrho = 0$ corresponds to the de Sitter solution studied in Remark \ref{rem:dS}). About the violation of NEC is closed FLRW spacetimes, see also \cite{Parker1973}. Violation of ANEC requires that
\be
\label{eqn:ANEC}
    \mathscr{A}[\Gamma] \doteq \int_\Gamma T_{\mu\nu}\left(\Gamma(\lambda)\right) \ell^\mu \ell^\nu \d\lambda < 0.
\ee
along a complete null geodesic $\Gamma$  with tangent vector field $\ell^\mu$ \cite{Graham2007}. For some recent analysis about violation of ANEC in FLRW spacetimes with $k=0,\pm 1$, see \cite{Burwig2025,Burwig2026}.

To see such a violation, consider the quantum stress-energy tensor \Eq \eqref{eqn:RSET-ml-conf} with a non-vanishing state-dependent constant $C_\omega > 0$ (the case $C_\omega = 0$ was studied in Section \ref{sub:freedom-zero}). Denoting with
\be
\label{eqn:X}
    X(\eta) \doteq \frac{1 + H^2(\eta)}{a^2(\eta)} > 0,
\ee
the energy-constraint \eqref{eqn:energyconst-C} evaluated at $\eta \in I_\eta \subset \mathbb{R}$, $\eta >\eta_0$, reads
\be
\label{eqn:energyconst-X}
    \frac{3 X}{8 \pi G} = \frac{X^2}{960\pi^2} + \frac{C_\omega}{a^4}.
\ee
This last equation agrees with the cosmological  evolution equation given in \cite{Barvinsky2008}. Recalling the definition of length scale given in \Eq \eqref{eqn:length-scale-gamma0}, and hence setting
\be
\label{eqn:constants-NEC}
    \ell^2 = \frac{G}{360 \pi}, \qquad c_\omega \doteq 960\pi^2C_\omega, \qquad \Delta \doteq \sqrt{1-\frac{4 \ell^4 c_\omega}{a^4}},
\ee
solutions of \Eq \eqref{eqn:energyconst-X} are given by
\be
\label{eqn:branch-NEC}
    X_\pm(\eta) = \frac{1}{2 \ell^2} \left( 1 \pm \Delta \right).
\ee
Since the traced equation provides
\be
\label{eqn:trace-eq-massless-gamma0-C}
    H' = \frac{1+ H^2 }{2 \ell^2 X -1}
    = \frac{1+ H^2}{\Delta},
\ee 
we infer that the positive branch $X_+(\eta)$ displays a bounce, in which the bouncing point $\eta =\eta_\mathrm{b}$ is obtained by solving $H(\eta_\mathrm{b}) = 0$. Imposing this in \Eq \eqref{eqn:energyconst-X} yields
\be
    X(\eta_\mathrm{b}) = X_\mathrm{b} = \frac{1}{\ell^2(1+c_\omega)},
\ee
thus showing that $X_+(\eta)$ describes a bounce ($H'_+ > 0$) for $c_\omega \in (0,1)$. Based on this, we can prove that the NEC is strictly violated throughout the regular portion $X_+(\eta)$ of that collapsing branch.

\begin{proposition}
    Let $(\cM,g)$ be a four-dimensional closed FLRW spacetime \eqref{eqn:RW-metric} in conformal coordinates $(\eta,\chi,\Omega)$, and let $\phi$ a massless, conformally coupled scalar field whose backreaction drives the traced semiclassical Einstein equation \eqref{eqn:trace-eq-massless} with $\gamma = 0$. Consider a (sufficiently regular) homogeneous and isotropic state $\bm \omega$ in which the quantum stress-energy tensor is given by \Eq \eqref{eqn:RSET-ml-conf}, with $C_\omega > 0$.
    
    On the positive branch $X_+(\eta)$ given in \Eq \eqref{eqn:branch-NEC} it holds that
    \be
    \label{eq:NEC-viol}
        \expvalom{\varrho} + \expvalom{p} = - \frac{4 C_\omega}{3 a^4 \Delta} < 0.
    \ee
    for all $\eta \in I_\eta$.
\end{proposition}

\begin{proof}
    Let us recall the expressions for the renormalised energy density and pressure for $\gamma = 0$,
    \be
        \expvalom{\varrho} = \frac{(1+ H^2)^2}{960\pi^2 a^4} + \frac{C_\omega}{a^4}, \qquad \expvalom{p} = \frac{\left(1+ H^2\right)\left(1+ H^2 - 4 H' \right)}{2880\pi^2 a^4} + \frac{C_\omega}{3 a^4},
    \ee
    then
    \be
     \label{eqn:rho+p}
        \expvalom{\varrho} + \expvalom{p} = \frac{(1+ H^2)(1+ H^2 - H')}{720\pi^2 a^4} + \frac{4 C_\omega}{3 a^4}.
    \ee
    Using the semiclassical Einstein equations 
    \be
        \expvalom{\varrho} + \expvalom{p} = \frac{2}{8 \pi G a^2} (1 + H^2 - H'),
    \ee
    \Eq \eqref{eqn:rho+p} can be written as
    \be
         \left(1 - 2 \ell^2 \frac{1 + H^2}{a^2}\right)(\expvalom{\varrho} + \expvalom{p}) = \frac{4 C_\omega}{3 a^4}
    \ee
Hence, recalling the definition of $X_+$ given in \Eq \eqref{eqn:branch-NEC}, such that $1 - 2 \ell^2 X_+ < 0$, \Eq \eqref{eq:NEC-viol} immediately follows, thus proving that \Eq \eqref{eqn:NEC} is strictly violated on $X_+(\eta)$ for all $\eta \geq \eta_0$ on that branch.

\end{proof}

\begin{theorem}
    Setting $0 < c_\omega <1$, let $X_+^*$ be the maximal future inner solution on the branch $X_+$ arising from the initial data at $\eta=\eta_0$. Denote by $I_+ = [\eta_0,\eta_+)$ its maximal future interval and by 
    \be
        \label{eqn:length-max}
        \mathscr L_+ \doteq \eta_+ - \eta_0.
    \ee
   its length. If $\mathscr L_+ \leq \chi_0$, then there exists a future-directed, affinely parametrised null geodesic $\Gamma(\lambda): I_\Gamma\rightarrow\mathcal M_{\mathrm{int}}$, with $I_\Gamma=[0,+\infty)$, which starts from the center of the star on the initial hypersurface $\eta=\eta_0$, is future complete, and remains entirely within the stellar interior $\cM_{\mathrm{int}}$. Also, denoting with $\ell^\mu = \d\Gamma^\mu/\d\lambda$ its tangent vector, the half-averaged null energy is finite on $\Gamma$ and strictly negative
   \bea
   \mathscr{A}^+_\omega[\Gamma] \doteq \int_0^{+\infty} \expvalom{T_{\mu\nu}} \bigl(\Gamma(\lambda)\bigr) \ell^\mu \ell^\nu \d\lambda = - \frac{180 c_\omega}{G^2}  \int_{\mathcal H_0}^{+\infty} \frac{1 + H^2}{\bigl[(1 + H^2)^2 + c_\omega\bigr]^2} dH < 0.
   \eea
\end{theorem}

\begin{proof}
    
To study the strict violation of half-ANEC, let $\Gamma: I_\Gamma \to \mathcal{M}$ be a future-directed, affinely parametrized null geodesic, with tangent vector field $\ell^\mu = \d\Gamma^\mu/ \d\lambda$. For a compact interval $J=[\lambda_1,\lambda_2] \Subset I_\Gamma$, such that $ \Gamma(J) \subset \mathcal{M}_{\mathrm{int}}$, we define the averaged null energy on the segment $\Gamma|_J$ by
\be
 \label{eqn:ANEC-J}
    \mathscr{A}_\omega \left[ \Gamma|_J \right] \doteq \int_J \expvalom{T_{\mu\nu}} \bigl(\Gamma(\lambda)\bigr)
    \ell^\mu(\lambda)\ell ^\nu(\lambda) \d\lambda.
\ee 

Since $\partial_\eta^\mu$ is a conformal Killing vector, the quantity
    \be
        q = - g_{\mu\nu} \partial_\eta^\mu \ell^\nu = a^2 \ell^\eta
    \ee
is constant along $\Gamma$, in particular $\d \lambda/\d\eta = a^2/q > 0$. Then, after rescaling $\lambda$ in such a way that $q=1$ and
\be
    \lambda(\eta_0) = 0, \qquad \lambda(\eta) = \int_{\eta_0}^{\eta} a^2(s) \d s,
\ee
\Eq \eqref{eqn:ANEC-J} can be written as
\be
    \mathscr{A}_\omega \left[ \Gamma|_J \right] = \int_{\eta_1}^{\eta_2} \left( \expvalom{\varrho} + \expvalom{p} \right) \d \eta,
\ee
with $\eta_{1,2} \doteq \eta(\lambda_{1,2})$. To study the sign of this integral, we employ again the two semiclassical equations written as
\be
    a^2(1 + H^2) = \ell^2 \left( c_\omega + (1+H^2)^2 \right), \qquad a^2 (1 + H^2 + H') = 2 \ell^2 (1+H^2)H'
\ee
where the definitions of the constants $\ell^2$ and $c_\omega$ were given in \Eq \eqref{eqn:constants-NEC}, with
\be
    \Delta = \frac{(1 + H^2)^2 - c_\omega}{(1 + H^2)^2 + c_\omega} = \frac{1 + H^2}{H'}.
\ee
On the branch $H_+$ where $H'_+ > 0$ and $\Delta > 0$, it holds that
\bea
    \frac{\expvalom{\varrho} + \expvalom{p}}{H'} &=& \frac{2}{8 \pi G a^2} \left( \frac{1 + H^2}{H'} - 1 \right) = \frac{2}{8 \pi G a^2} \left( \frac{(1 + H^2)^2 - c_\omega}{(1 + H^2)^2 + c_\omega} - 1\right).
\eea
Since $\d H = H' \d \eta$ is regular on $H_+$, and 
\be 
\frac{\d \eta}{d H}\bigg\lvert_{H_+} = \frac{\left(1+ H_+^2\right)^2 - c_\omega}{\left(1+ H_+^2\right)\left( \left(1+ H_+^2\right)^2 +c_\omega \right)} > 0,
\ee
we therefore obtain 
\be
    \mathscr{A}_\omega \left[ \Gamma|_J \right] = - \frac{180 c_\omega}{G^2} \int_{H_1}^{H_2} \frac{1 + H^2}{\left( \left(1+ H^2\right)^2 +c_\omega \right)^2} \d H < 0,
\ee
with $H_{1,2} \doteq H_+(\eta_{1,2})$.

Let us study now the corresponding half-ANEC on the same positive branch. Since
\be
    \frac{\d \lambda}{\d H} = \frac{a^2}{q}\frac{\d \eta}{\d H} = \frac{\ell^2}{q} \left( 1 - \frac{c_\omega}{\left(1+ H^2\right)^2} \right) > 0, \qquad c_\omega \in (0,1),
\ee
there exists maximal solution $X^*_+(\eta)$ that covers all the admissible values starting from the initial value $H(\eta_0) = H_0$; namely, it is half-complete in the future of $\eta_0$.

To see that it may be chosen to lay entirely in the interior of the star, let us evaluate \Eq \eqref{eqn:length-max} on the maximal interval, namely
\bea
    \mathscr{L}_+ &=& \int_{H_0}^\infty \frac{\d \eta}{dH}\bigg\lvert_{H_+} \d H = \int_{H_0}^\infty \frac{\left(1+ H^2\right)^2 - c_\omega}{\left(1+ H^2\right)\left( \left(1+ H^2\right)^2 + c_\omega \right)} \d H > 0.
\eea

Consider now a null, future-directed, radial geodesic starting from the center at $\eta=\eta_0$. i.e., $\chi(\eta_0) = 0$, then the comoving coordinate along a single branch of the bounce must satisfy
\be
   \chi(\eta) = |\eta - \eta_0| < \mathscr{L}_+ \leq \chi_0
\ee
for $\eta \in [\eta_0,\eta_+)$ to ensure that the geodesic lays within the interior. For this class of half-complete null geodesics, and choosing $q=1$ as before, we finally obtain   
\bea
    \mathscr{A}^+_\omega[\Gamma] &=& \int_{I_\Gamma} \expvalom{T_{\mu\nu}}\left(\Gamma(\lambda)\right) \ell^\mu \ell^\nu \d\lambda \nonumber \\
    &=& - \frac{180 c_\omega}{G^2} \int_{H_0}^\infty \frac{1 + H^2}{\left( \left(1+ H^2\right)^2 + c_\omega \right)^2} \d H < 0,
\eea
thus showing the violation.   
\end{proof}

\subsection{The General Case}

Here, we will examine the case where $\gamma \neq 0$. As we discussed in Sec.~\ref{sec:numerics} this case can only be analyzed numerically. 

As we are in an FLRW spacetime we examine
\bea
\expvalom{\varrho} &=& \frac{1}{960\pi^2 a(\eta)^4}\left(1 + \left(\frac{a'(\eta)}{a(\eta)}\right)^2\right)^2 + \frac{18\gamma}{6\,a(\eta)^7}\big(a(\eta)^3 - 2a(\eta)\,a'(\eta)^2 \nonumber \\
&&- a(\eta)\,a''(\eta)^2 + 2a(\eta)\,a'(\eta)\,a'''(\eta) - 4a'(\eta)^2 a''(\eta)\big) \,,
\eea
and
\be
\expvalom{p} = -\frac{1}{8\pi G\, a(\eta)^2}\left(\frac{2a''(\eta)}{a(\eta)} - \left(\frac{a'(\eta)}{a(\eta)}\right)^2 + 1\right) \,,
\ee
from Eqs.~\eqref{eqn:rho} and \eqref{eqn:press} respectively. We use the numerical evolution of $a(\eta)$ derived to examine the evolution of $\expvalom{\varrho}+\expvalom{p}$. 

\begin{figure}
\begin{subfigure}{0.45\textwidth}
\centering
\includegraphics[height=4.5cm]{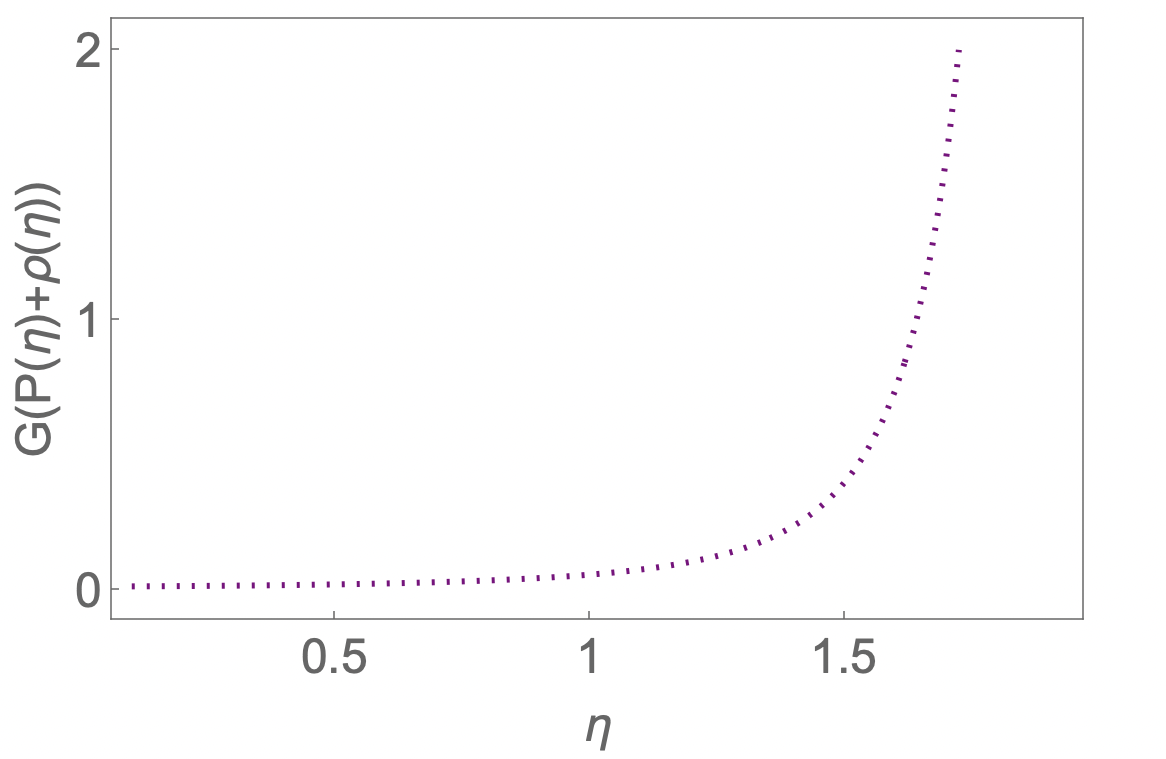}
\caption{Plot of the NEC normalized by $G$ for a singular solution $\lambda_\gamma^2=1$. }
\end{subfigure}
\begin{subfigure}{0.45\textwidth}
\centering
\includegraphics[height=4.5cm]{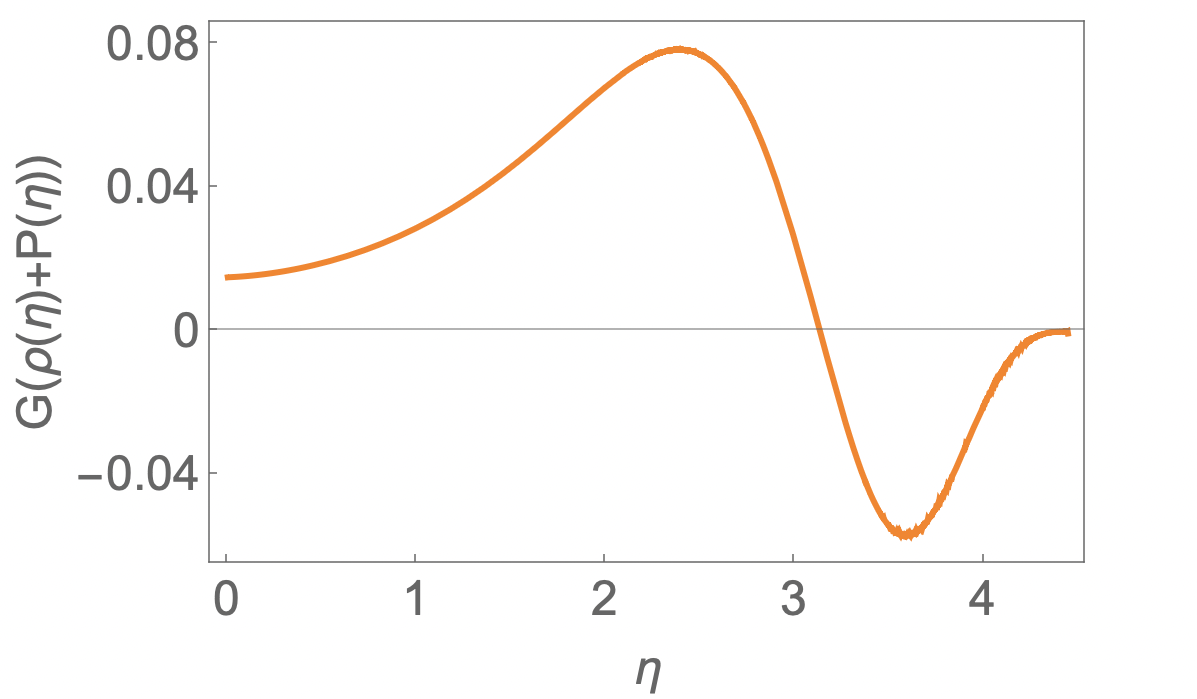}
\caption{Plot of the NEC normalized by $G$ for a marginal solution $\lambda_\gamma^2=2.5$. }
\end{subfigure}
\begin{subfigure}{0.45\textwidth}
\centering
\includegraphics[height=4.5cm]{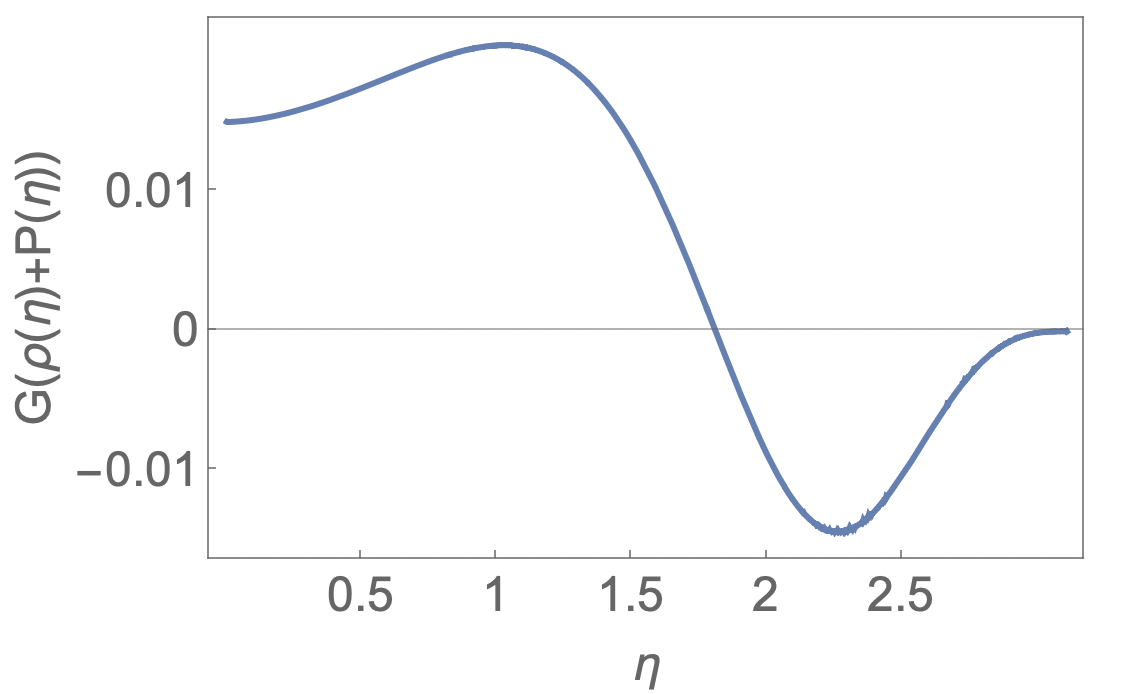}
\caption{Plot of the NEC normalized by $G$ for a bounce solution $\lambda_\gamma^2=6$}
\end{subfigure}
\caption{Plots of the NEC for the general case for $d=0.94$ and $a_0'<0$. The purple dotted line is for $\lambda_\gamma^2=1$ and we have collapse and singularity formation while the NEC is always obeyed. The blue line is for $\lambda_\gamma^2=6$ and the star never collapses. Finally the orange line is for $\lambda_\gamma^2=2.5$ and it does not collapse but it is a marginal case. For both of these cases we have NEC violation which is stronger for the marginal case.}
\label{fig:genNEC}
\end{figure}

Concentrating on the case where $a_0'<0$, we have three different options: the singular case, the bounce case and the marginal case. These cases are shown in Fig.~\ref{fig:gensing}. The NEC for these three cases, especially the bounce ones is of interest. Indeed we observe violation of the NEC for both the marginal and the bounce case but not the singular one (see Fig.~\ref{fig:genNEC}). 

However, when we check the half-ANEC the results are different. Numerically integrating from $\eta=0$, all three cases are positive. The singularity case is diverging while the bounce and marginal case integrate to a close-to-zero but positive number. 

\section{Discussion}
\label{sec:discussion}

In this work we studied gravitational collapse in semiclassical gravity by solving the initial value problem for the semiclassical Einstein equation. We modeled the interior of a collapsing star as a closed Friedmann--Lema\^{i}tre--Robertson--Walker spacetime, so that it is homogeneous and isotropic. As matter content we considered a conformally coupled massless scalar field, for which the state-dependent contributions to the trace of the semiclassical Einstein equation vanish. We nevertheless retained the full renormalization freedom permitted in curved spacetime, and examined how it affects both the dynamics of the collapse and the structure of the horizons.

When the renormalization freedom is set to zero, the system can be solved analytically. In this case the collapse can end in a bounce after the surface of the star has crossed the apparent horizon. However, this bounce occurs at a sub-Planckian scale, where the semiclassical approximation can no longer be trusted, so it lies outside the regime of validity of our model. The remaining cases were studied numerically. Bounces occur both for an initially static configuration ($H_0 = 0$) and in the general case, but in none of these did the surface of the star cross the apparent horizon before bouncing. Since no trapped surfaces form, the hypotheses of the classical singularity theorems are not met, and these solutions avoid a singularity while remaining within the semiclassical regime. The dependence on the renormalization parameter $\gamma$ is, however, sensitive to the initial conditions: for an initially contracting configuration, larger values of $\gamma$ favor a bounce, whereas for an initially expanding one the opposite trend is observed. We do not currently have a satisfactory explanation for this asymmetry within the present model.

We also examined the null energy condition (NEC). For $\gamma = 0$ the NEC is identically saturated in the conformal vacuum, i.e., for vanishing constant $C_\omega$, whereas it is strictly violated for strictly positive constants; in the general case we observe violation of the NEC in all the bouncing solutions, even with the choice of the conformal vacuum. The half-averaged null energy condition (half-ANEC), however, is satisfied in the case of semiclassical bounce solutions but not in all the Planckian bounce ones. This indicates that the semiclassical singularity theorem of Ref.~\cite{Fewster:2021mmz} can be applied to this setting, and motivates a more detailed study of quantum energy inequalities in these spacetimes. We should note the different model considered for this theorem: it was for a massive minimally coupled field. However, it is expected that an analogous theorem with different constants will hold for the massless conformally coupled case. 

Several extensions of this work suggest themselves. The most immediate is to consider massive fields and fields with arbitrary curvature coupling. This is not straightforward, since the state-dependent contributions no longer drop out of the trace equation and would have to be analyzed explicitly, thus requiring a good notion of sufficiently regular quantum state defined within the stellar interior. Another important direction is to go beyond homogeneity. A natural first step would be a perturbative treatment of inhomogeneities around the homogeneous background studied here.

\begin{acknowledgments}
We thank Eli Hawkins, Daan Janssen, Valter Moretti, and Nicola Pinamonti for useful discussions.
\end{acknowledgments}

\section*{Funding} 
This work was financed by the European Union - NextGenerationEU - National Recovery and Resilience Plan (NRRP) - Mission 4 Component 2 Investment 1.2 - “Funding projects presented by young researchers" Seal of Excellence PNRR Young Researchers, “SPACE project" - SOE20240000129 - CUP E63C24002410003.

\section*{AI Disclosure} 

AI models were employed during the preparation of this manuscript for linguistic editing, perform and cross-check calculations, check for inaccuracies, draft selected passages of the manuscript, and identify potentially missing and relevant literature. All mathematical statements, proofs, and calculations -- including those assisted by AI -- were independently checked and verified by the authors, who also conducted the final review and assessment of the relevant literature. The authors take full responsibility for the final manuscript.

\bibliographystyle{utphys}
\bibliography{biblio}

\end{document}